\documentclass[fleqn,usenatbib,tbtags]{mnras}

\usepackage{newtxtext,newtxmath}

\usepackage[T1]{fontenc}

\DeclareRobustCommand{\VAN}[3]{#2}
\let\VANthebibliography\thebibliography
\def\thebibliography{\DeclareRobustCommand{\VAN}[3]{##3}\VANthebibliography}

\usepackage{graphicx}	%
\usepackage{amsmath}	%
\usepackage{lipsum}
\usepackage{lineno}
\usepackage{xcolor}
\usepackage{comment}

\newcommand{\acronym}{\texttt{AmoRET}}

\title[SBI amortised retrievals of hot Jupiters]{\acronym: Amortised Multi-Target Retrievals of hot Jupiters with Simulation-Based Inference}

\author[M. Heim et al.]{Matthias Heim,$^{1,2}$\thanks{E-mail: heim.ma@lmu.de}
Konstantin Karchev,$^{3,4}$
Anna Lueber,$^{1}$
Jake Taylor,$^{5}$
Chloe Fisher,$^{5}$
Roberto Trotta$^{4,6,7,8}$
\newauthor
and Kevin Heng$^{1,2,9}$
\\
$^{1}$Ludwig Maximilian University, Faculty of Physics, Scheinerstr. 1, 81679, Munich, Bavaria\\
$^{2}$Munich Center for Geoastronomy, Ludwig Maximilian University, Theresienstr. 41, 80333 Munich, Bavaria\\
$^{3}$Institute of Cosmos Sciences, University of Barcelona, Martí i Franquès 1, 08028 Barcelona, Spain\\
$^{4}$Theoretical and Scientific Data Science, Scuola Internazionale Superiore di Studi Avanzati (SISSA), via Bonomea 265, 34136 Trieste, Italy\\
$^{5}$Department of Physics, University of Oxford, Keble Road, Oxford, OX1 3RH, UK\\
$^{6}$Astrophysics Group, Physics Department, Blackett Lab, Imperial College London, Prince Consort Road, London SW7 2AZ, UK\\
$^{7}$INFN, National Institute for Nuclear Physics, Via Valerio 2, 34127 Trieste, Italy\\
$^{8}$Italian Research Center on High-Performance Computing, Big Data and Quantum Computing, Via Magnanelli 2, 40033 Casalecchio di Reno, Italy\\
$^{9}$University College London, Department of Physics \& Astronomy, Gower St, London, WC1E 6BT, UK\\
}

\date{Accepted XXX. Received YYY; in original form ZZZ}

\pubyear{\the\year{}}

\begin{document}
\label{firstpage}
\pagerange{\pageref{firstpage}--\pageref{lastpage}}
\maketitle

\begin{abstract}
The James Webb Space Telescope (JWST) has greatly advanced our understanding of exoplanetary atmospheres, particularly thanks to transmission spectroscopy data, which provided unprecedented insights into atmospheric composition, structure, and chemistry. However, the inference approach adopted to date to interpret these data, known as atmospheric retrieval, is compute-intensive. Until now, machine learning approaches to accelerate these analyses have been either restricted to synthetic data or require retraining for individual observations, severely limiting their time-saving benefits. We introduce Amortised Retrievals of Exoplanets in Transmission (\acronym), a multi-target, amortised simulation-based inference retrieval framework capable of analysing diverse hot Jupiter observations from the same instrument without the need for retraining. Applying this code to six transmission spectra from the JWST BOWIE-ALIGN survey, encompassing a variety of planetary radii, temperatures, and compositions, we present the largest fully amortised machine-learning analysis of observed exoplanetary transmission spectra. After a one-off training cost of 45 minutes, \acronym\, reduces the time required to analyse a  transmission spectrum to just 50 milliseconds on a single NVIDIA V100 GPU. We demonstrate that \acronym\, delivers marginal parameter constraints consistent with likelihood-based Bayesian analyses using nested sampling, and allows for the detailed exploration of parameter degeneracies. Because our framework scales to an arbitrarily large number of planets with almost no additional compute, it removes a critical computational bottleneck, thus enabling the large-scale population studies required to fully exploit data from JWST and from the upcoming Ariel mission.
\end{abstract}


\section{Introduction}
The successful launch of the James Webb Space Telescope (JWST) marked the beginning of a new era of exoplanetary characterisation. Transmission spectroscopy \citep[e.g.,][]{seager_theoretical_2000,brown_transmission_2001,charbonneau_detection_2002}, in particular, has yielded high-quality datasets that provide unprecedented insights into the atmospheric composition, thermal structure, and underlying chemistry of these distant worlds \citep[e.g.,][]{ahrer_identification_2023,alderson_early_2023,rustamkulov_early_2023,welbanks_high_2024,felix_evidence_2025,gapp_atmospheric_2026}. As the volume and quality of these observations continue to grow, the focus of the exoplanet community is naturally shifting from the analysis of individual targets to comprehensive, population-level demographic studies \citep{fu_statistical_2025}.

However, interpreting these rich datasets relies on atmospheric retrievals, a computationally demanding\footnote{See the review of \citet{k_barstow_computational_2026} on the outstanding computational challenges of atmospheric retrievals.} inverse process that traditionally employs Bayesian sampling algorithms, such as nested sampling \citep{skilling_nested_2004}. These likelihood-based methods require millions of forward model evaluations to accurately map the joint posterior distribution over a complex parameter space. While highly informative, this immense computational bottleneck makes large-scale, multi-target surveys prohibitively expensive and time-consuming.

Machine learning techniques have been proposed to accelerate
atmospheric retrievals
\citep{marquez-neila_supervised_2018,zingales_exogan_2018,fisher_interpreting_2020,
nixon_assessment_2020,dahlbudding_approximating_2024,
martinez_floppity_2024,yip_sample_2024,gebhard_flow_2025,
lueber_near-instantaneous_2025}.
Specifically simulation-based inference (SBI) has emerged as a state-of-the-art method for accelerated retrievals, allowing in some cases to shift the computational burden away from the inference stage to an up-front training cost that needs to be expended only once for a given instrument \citep[for a review, see][]{cranmer_frontier_2020}. 
Recent SBI applications include
neural posterior estimation with normalising flows
\citep{vasist_neural_2023,aubin_simulation-based_2023,vasist_panchromatic_2025},
sequential inference \citep{martinez_floppity_2024}, and
flow matching posterior estimation \citep{gebhard_flow_2025}.
These studies demonstrate several routes to accelerating
retrievals. Specifically, \cite{gebhard_flow_2025} showed that for atmospheric retrievals, conditioning a neural posterior estimator on the assumed noise level of a spectrum allows a single trained network to be reused for retrievals under different noise assumptions, without retraining.

Applications to observed spectra have demonstrated
the potential of these methods. For example,
\citet{ardevol_martinez_convolutional_2022} analysed 48 Hubble
WFC3 spectra, although their approach required retraining for
each observational noise profile.
In \citet{lueber_near-instantaneous_2025}, a subset of the present authors introduced \texttt{FASTER}, a method that applies neural ratio estimation (NRE) to the JWST transmission spectrum of WASP-39b, and used it both to compare parameter posteriors against those from nested sampling and to perform Bayesian model selection. Their network and training was specifically designed to analyse the transmission spectrum of WASP-39b.
Here, we extend this
framework to analyse multiple observed targets using the same amortised network for all targets, allowing to reuse the trained network on multiple datasets without computationally expensive retraining. Once trained, Amortised Retrievals of Exoplanets in Transmission (\acronym) performs near-instantaneous
retrievals from transmission spectra spanning a range of
noise levels and planetary properties.

We apply \acronym\, to observations of six hot Jupiters from the JWST BOWIE-ALIGN survey \citep{kirk_bowie-align_2024} taken with JWST's NIRSpec G395H instrument, conducting the first amortised machine-learning analysis of real transmission spectra to date without target-specific retraining. Specifically, we demonstrate that our method can:
\begin{itemize}
    \item Derive accurate marginal constraints for parameters of an atmospheric model across multiple targets using a single neural network, eliminating the need for target-specific retraining.
    \item Extract 2D joint posterior distributions to explicitly map and diagnose complex physical degeneracies.
    \item Robustly handle observational noise and estimate the residual error alongside physical parameters.
    \item Accelerate the retrieval process from multiple computational hours to mere seconds, providing the scalable infrastructure required to fully exploit current and future JWST data and the impending catalogue from the Ariel mission.
\end{itemize}

\section{The BOWIE-ALIGN JWST Survey}
The real observations analysed in this work are drawn from the BOWIE-ALIGN survey \citep{kirk_bowie-align_2024}, a comparative JWST transmission spectroscopy program designed to test whether the atmospheric compositions of hot Jupiters depend on their migration histories \citep{penzlin_bowie-align_2024}. The overarching survey aims to measure the carbon-to-oxygen (C/O) ratios and metallicities of a carefully selected sample of eight hot Jupiters orbiting F-type stars. 

We selected this sample of JWST spectra primarily for its uniform reduction strategy. The survey design ensures that all observations are extracted using an identical wavelength grid. This homogeneity is highly advantageous for our machine learning application, as a non-uniform grid would require more complex network architectures. Datasets with disparate binning schemes would otherwise necessitate either complete re-reduction or interpolation onto the network's training grid (see discussion in Section~\ref{sec:limitations}).

As part of the BOWIE-ALIGN reduction strategy, each observation is processed using multiple independent data reduction codes, including \texttt{Tiberius} \citep{kirk_rayleigh_2017,kirk_access_2021}, \texttt{Eureka!} \citep{bell_eureka_2022}, and \texttt{ExoTiC-JEDI} \citep{alderson_exo-ticexotic-jedi_2022}. For this work, we use the $R=100$ \texttt{Tiberius}
reductions for all six observed spectra. They provide the
common wavelength grid used to bin our \texttt{BeAR}
simulations while the reported uncertainties for WASP-94Ab
also provide the starting point for our baseline noise model (see Section~\ref{sec:noise_model}). This choice is arbitrary however, as our model can be applied to other data reductions without retraining, as long as the data uses the same spectral grid. We limit this work to the \texttt{Tiberius} data as a full comparison between data reductions is beyond the scope of this work, especially due to the computational burden of the necessary nested sampling runs for comparison.

\begin{figure}
	\includegraphics[width=\linewidth]{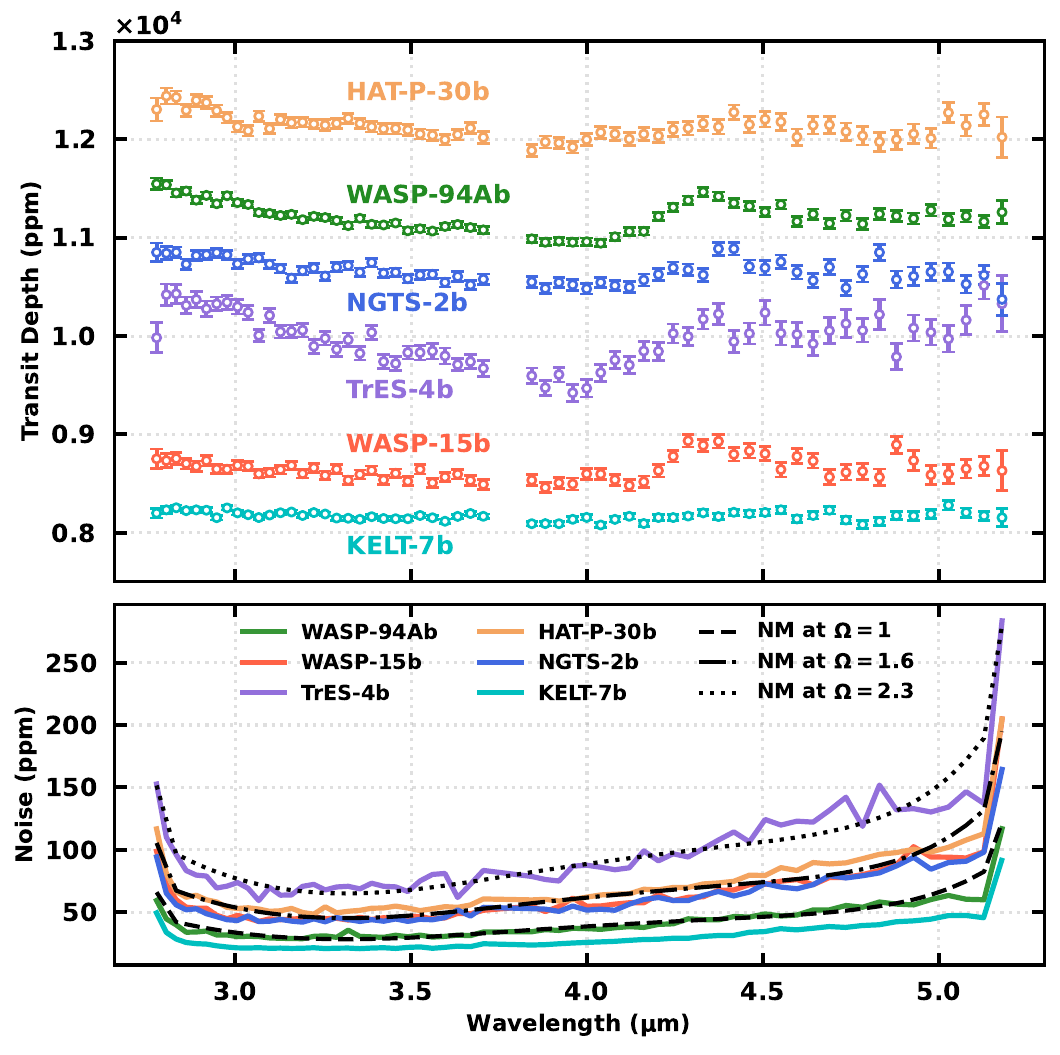}
    \caption{The six datasets analysed in this work from the BOWIE-ALIGN survey \citep{kirk_bowie-align_2024} along with their observational uncertainties (top), where the spectrum of NGTS-2b has been offset by 800\,ppm for better visibility. The observational uncertainties for each target (coloured lines) are compared with the smooth noise model (NM) introduced in Section~\ref{sec:noise_model} for different noise scales $\Omega$ (bottom). The noise model captures the shape of the reported uncertainties at different wavelengths. }
    \label{fig:noise_comp}
\end{figure}

At the time of writing this paper, six transmission spectra are publicly available (see Figure~\ref{fig:noise_comp} and Table~\ref{tab:bowie_planets} for references that include links to the data).
Each observation provides transit depths
$\mathbf{D}_0=(D_{0,1},\ldots,D_{0,N})$ on the common wavelength
grid, together with reported uncertainties for those bins.
Table~\ref{tab:bowie_planets} lists these six planets along with the system-specific parameters used for the nested sampling comparison runs and for conditioning the SBI retrievals (see Section~\ref{subsec:conditioning}). 
Our trained model remains fully applicable to any (future) data reduced to the same grid, as long as the parameters are expected to fall within the prior bounds defined in Table~\ref{tab:forward_model_priors}.
\begin{table}
    \centering
    \caption{Stellar and planetary parameters for the six hot
    Jupiters analysed in this work.
    The central values of $R_\star$ and $\log g$ are used
    as fixed conditioning inputs for SBI. The quoted $\log g$
    uncertainties describe the external constraints.
    The noise scale parameter, $\Omega$, is defined in
    Section~\ref{sec:noise_model}.
    For WASP-94Ab, $\log g$ is calculated from the RV and
    transit parameters given by \citet{stassun_accurate_2017},
    assuming a circular orbit. For KELT-7b, it is calculated
    from the mass and radius reported by
    \citet{ahrer_bowie-align_2025}.}
    \label{tab:bowie_planets}
    \setlength{\tabcolsep}{3pt}
    \small
    \begin{tabular}{lcccc}
        \hline
        Planet & $R_\star$ ($R_{\odot}$) & $\log g$ (cgs)
        & $\Omega$ & Reference \\
        \hline
        TrES-4b & $1.81$ & $2.60\pm0.15$
        & $2.3$ & \cite{meech_bowie-align_2025} \\
        WASP-94Ab & $1.578$ & $2.696\pm0.091$
        & $1.0$ & \cite{ahrer_tracing_2025} \\
        KELT-7b & $1.768$ & $3.13\pm0.08$
        & $0.7$ & \cite{ahrer_bowie-align_2025} \\
        WASP-15b & $1.477$ & $2.828\pm0.041$
        & $1.5$ & \cite{kirk_bowie-align_2025} \\
        NGTS-2b & $1.702$ & $2.858\pm0.026$
        & $1.5$ & \cite{fairman_bowie-align_2026} \\
        HAT-P-30b & $1.215$ & $2.96\pm0.03$
        & $1.7$ & \cite{claringbold_bowie-align_2026} \\
        \hline
    \end{tabular}
\end{table}

\section{Methodology}
Our methodology is an evolution of the \texttt{FASTER} simulation-based inference approach of \citet{lueber_near-instantaneous_2025}, which relies on a forward simulator of transmission spectroscopy and a neural network that derives parameter posteriors. In this section, we explain the key changes and improvements made on both fronts to extend the framework's applicability over a range of diverse planetary configurations.

\subsection{Forward modelling}
The forward simulator has two primary components: a physics-based model of the planetary atmosphere and an instrumental model to account for observational noise and other effects.

\subsubsection{Atmospheric forward model}
\label{sec:phys_forward_model}
The atmospheric forward model simulates the radiative processes governing the transit of stellar light through a planetary atmosphere. Functionally, this model executes five steps:

\begin{enumerate}
    \item Discretising the atmosphere into a grid of pressure and altitude layers.
    \item Parametrising each layer with a localised pressure-temperature (P--T) profile, chemical abundances, and aerosol properties (e.g., clouds or hazes).
    \item Computing the wavelength-dependent opacities for each discrete layer.
    \item Solving the radiative transfer equation along the line-of-sight geometry through the planetary limb to generate a high-resolution transmission spectrum.
    \item Binning the high-resolution spectrum to match a given wavelength grid and resolution.
\end{enumerate}

We use the retrieval code \texttt{BeAR}\footnote{https://newstrangeworlds.github.io/BeAR} \citep{kitzmann_helios-r2_2020,wang_bear_2026} as the forward model to generate synthetic spectra for training the SBI framework. The nested sampler (NS) included within \texttt{BeAR} \citep[\texttt{MultiNest},][]{feroz_multimodal_2008,feroz_multinest_2009,feroz_importance_2019}
provides reference retrieval results. We discretise the atmosphere into 100 equally spaced layers in log-pressure space, spanning $P \in [10^{-6}, 10]$ bar. An isothermal temperature profile, defined by a single parameter, is applied uniformly across all layers. Planetary radius $R_{\rm P}$, stellar radius $R_\star$, and surface gravity $\log g$ further parametrise the model to determine atmospheric scale height and transit depth. The planetary radius is defined at the lower atmospheric boundary and surface gravity is constant throughout all layers.

Pre-calculated cross-section tables provide opacities for seven chemical species: H$_2$O \citep{polyansky_exomol_2018}, CO$_2$ \citep{tashkun_cdsd-4000_2011}, CO \citep{li_rovibrational_2015}, CH$_4$ \citep{yurchenko_exomol_2014}, HCN \citep{barber_exomol_2014}, H$_2$S \citep{azzam_exomol_2016}, and SO$_2$ \citep{underwood_exomol_2016}. For a given set of abundances, a background mixture of H$_2$ and He at solar ratio fills the remaining atmospheric volume. The forward model includes collision-induced absorption (CIA) contributions from H$_2$--H$_2$ \citep{abel_collision-induced_2011} and H$_2$--He \citep{abel_infrared_2012}.

For the grey cloud (GC) model, a wavelength-independent absorber represents aerosols. An optical depth $\tau_\mathrm{cloud}$, a cloud-top pressure $P_\mathrm{cloud}$, and a cloud-bottom pressure $P_\mathrm{bottom}$ parametrise this aerosol layer. We only vary $P_\mathrm{cloud}$ during training and fix the optical depth to $\log\tau=2$ and $P_\mathrm{bottom}$ to the lower boundary (10 bar), effectively modelling an opaque cloud deck below $P_\mathrm{cloud}$. This is motivated by the findings of \citet{lueber_near-instantaneous_2025}, who showed that a large part of the parameter space of the grey cloud model results in effectively cloud-free spectra. Section \ref{sec:clouds_discussion} further highlights this issue.

\subsubsection{Instrumental effects}
Beyond atmospheric properties, the forward model must also account for instrumental effects. JWST's NIRSpec G395H spectrograph uses two separate detectors, NRS1 and NRS2, which observe the ranges from $\sim2.8\mu$m to $\sim3.7\mu$m and $\sim3.8\mu$m to $\sim5.2\mu$m respectively, leaving a gap between them. Even carefully reduced spectra frequently exhibit a systematic offset in the transit depths measured between these two detectors \citep[e.g.,][]{moran_high_2023, kirk_bowie-align_2025}. We address this issue using a nuisance parameter that describes the relative offset of transit depths between NRS1 and NRS2. 

\subsubsection{Noise model}
\label{sec:noise_model}
Bridging the gap between mock spectra and real observations requires modelling the instrumental noise and accounting for additional systematics and (inadvertent) physical mis-modelling in a way that preserves the credibility of parameter inference. \citet{lueber_near-instantaneous_2025} based their noise model on the reported uncertainty estimates from the JWST PRISM transmission spectrum of the single target WASP-39b \citep{rustamkulov_early_2023}. For a generalised approach with multiple target exoplanets, the noise model must be able to accommodate the uncertainties of different observations, whose noise levels vary significantly due to physical factors, such as stellar brightness and transit duration, as well as choices made during data reduction, such as the number of groups per integration.

While target-specific noise variability must be accounted for, the wavelength-dependent shape of the noise profile is primarily governed by the detector-specific throughput and remains highly consistent for a given instrument \citep[e.g., see Figure 8 in][]{gordon_jwst_2026}. This consistency allows us to construct a baseline noise model for NIRSpec G395H, which captures the general wavelength dependence and can then be scaled to match the absolute noise levels of different observations. While this work derives its baseline uncertainties directly from the BOWIE-ALIGN survey data, future approaches could employ JWST-specific noise simulators, such as \texttt{PandExo} \citep{batalha_pandexo_2017}, to estimate this baseline model.

We construct the baseline noise profile on the BOWIE-ALIGN wavelength grid using the $R=100$ \texttt{Tiberius} data reduction of WASP-94Ab provided by \citet{ahrer_tracing_2025}. Since all uncertainties provided have a very similar trend, the choice of the dataset used to fit the baseline noise model is irrelevant. To prevent the model from overfitting to observation-specific variations, we fit a B-spline, $\eta(\lambda)$, to the reported one-sigma uncertainties as a function of wavelength using the \texttt{scipy} library \citep{2020SciPy-NMeth}. By applying smoothing ($s = 25N$, where $N$ is the number of data points), the algorithm places movable interior knots to capture the broad instrumental noise profile rather than local scatter. This yields a cubic spline ($k=3$) defined by 11 knots. Evaluating the fitted spline at the wavelength-bin centres $\lambda_i$ gives the baseline noise vector $\boldsymbol{\eta}=(\eta_1,\ldots,\eta_N)$, where $\eta_i$ is the baseline one-sigma noise in bin $i$. Because the noise increases steeply towards the detector edges, the fitted spline underestimates the noise towards the edges of the spectrum. Consequently, we manually adjusted the first two and final value of $\boldsymbol{\eta}$ to better match the reported data.

For each target $j$, a fitted scaling factor, $\Omega_j$, rescales this baseline to the specific noise level. This $\Omega_j$ is obtained by minimising the root-mean-square error (RMSE) between the noise model and the reported uncertainty, rounded up to the first decimal value in order to not underestimate the noise. Figure~\ref{fig:noise_comp} demonstrates how this model captures the observational uncertainties for the six targets we analyse. Following \citet{lueber_near-instantaneous_2025}, the total variance for each spectral point $i$ is modelled as
\begin{equation} \label{eq:variance}
    \sigma_\mathrm{ij}^2 = (\Omega_\mathrm{j}\eta_\mathrm{i})^2+\varsigma_\mathrm{j}^2,
\end{equation}
where the additional (and fitted) ``error inflation term'', $\varsigma_\mathrm{j}^2$, is meant to capture model misspecifications and unaccounted-for instrumental effects.

To generate noisy synthetic spectra for training, we uniformly sample $\Omega$ from $\mathcal{U}(0.5, 3)$ (since the given uncertainties in the datasets analysed do not exceed a noise level of $\Omega\approx2.3$) and draw $\varsigma$ from a log-uniform distribution between 0.1\,ppm and 200\,ppm. Comparative nested sampling runs showed no evidence for an error inflation above $\approx$100\,ppm, justifying this prior range. Table~\ref{tab:forward_model_priors} summarises the prior distributions and parameter ranges for both the atmospheric forward-model and the noise model.

\begin{table*}
	\centering
	\caption{Forward model parameters for the atmospheric and noise models used to generate the synthetic training data. For parameters inferred by the SBI framework, this training distribution establishes the implicit Bayesian prior. The parameters used for the grey cloud model are denoted as (GC).\\
    \textbf{Notes:}$^\ddag$Volume mixing ratios (VMRs) of the included chemical species: $i=\{$ H$_2$O, CO$_2$, CO, CH$_4$, HCN, H$_2$S and SO$_2\}$ . ${^\star}$As discussed in Section~\ref{subsec:MMW_Deg}, the training range for VMRs was restricted from an upper bound of $10^{-1}$ to $10^{-2}$ to ensure physically plausible solutions for hot Jupiters and to avoid degeneracies. $^\dagger$The planetary radius $R_{\rm P}$ is varied in the training set but is not inferred, the treatment of this parameter is detailed in Section~\ref{subsec:conditioning}.}
	\label{tab:forward_model_priors}
	\begin{tabular}{lcccr}
		\hline
		Parameter & Symbol & Training Range & Sampling Distribution & Unit\\
		\hline
		\multicolumn{5}{c}{\textit{Inferred Parameters}} \\
		\hline
		Temperature & $T_0$ & $[500,2000]$  & Uniform & Kelvin\\
		Volume mixing ratios$^\ddag$ & $X_i$ & $[10^{-12},10^{-2}]$$^\star$ & Log-Uniform & -\\
		NRS1/NRS2 Offset & offset & $[-150,150]$ & Uniform & ppm\\
		Error inflation parameter & $\varsigma$ & $[0.1,200]$ & Log-Uniform & ppm\\
		Cloud-top pressure (GC) & $P_\mathrm{cloud}$ & $[10^{-6},10]$  & Log-Uniform & bar\\
		\hline
		\multicolumn{5}{c}{\textit{Conditional \& Fixed Parameters}} \\
		\hline
		Surface gravity & $\log g$ & $[2.5,3.3]$ & Uniform & cgs\\
		Stellar radius & $R_\star$ & $[1.2,2]$  & Uniform & $R_\odot$\\
		Noise scale parameter & $\Omega$ & $[0.5,3]$ & Uniform & -\\
		Cloud optical depth (GC) & $\tau_\mathrm{cloud}$ & $10^{2}$ & Fixed & -\\
		\hline
		\multicolumn{5}{c}{\textit{Nuisance Parameters$^\dagger$}} \\
		\hline
		Planetary radius & $R_{\rm P}$ & $[0.6,2]$  & Uniform & $R_J$\\
		\hline
	\end{tabular}
\end{table*}

\subsubsection{Treatment of Observational Uncertainties}
For each target, a single scale factor $\Omega$ adjusts
the wavelength-dependent baseline uncertainty model to its
overall noise level. To ensure a comparable baseline between our SBI approach and traditional nested sampling, we apply this same noise treatment to both pipelines. Rather than using the raw observational uncertainties reported in the literature for the nested sampling retrievals, we assign the uncertainties generated by our scaled noise model. While this use of the same modelled uncertainties intentionally deviates from the usual analysis of these specific targets, it is a crucial control step designed to align the evaluation of the two inference methods as closely as possible.

\subsubsection{WASP-15b's Missing Data Point}
\label{subsec:missing_data}
The transmission spectrum of WASP-15b published by \citet{kirk_bowie-align_2025} lacks the final data point at a wavelength of $\sim 5.18\,\mu\mathrm{m}$, which is present in the other observations in our sample. This poses a structural challenge for our architecture, as our  neural network, as described in Section~\ref{subsec:Final_NN}, requires input vectors of a fixed, uniform dimension.

Therefore, we duplicate the value in the immediately preceding
wavelength bin and add synthetic noise based on the baseline
noise model at the missing bin's wavelength. While injecting artificial data could bias the absolute atmospheric constraints for WASP-15b, our primary objective in this study is methodological validation. We supply the same modified spectrum to both \acronym\,
and the nested sampling pipeline so that their inputs are
consistent. The inserted point is not an independent measurement
and could still affect both retrievals. We therefore perform a test where we inject different values for this missing data into the network to measure the posterior response to different values of proposed transit depth (Section~\ref{subsec:wasp15_cond}).

\subsection{Simulation-Based Inference}
\newcommand{\Data}{\mathbf{D}}
\newcommand{\Dext}{\mathbf{D}_{\rm ext}}
\newcommand{\hparams}{\boldsymbol{\psi}}
\newcommand{\iparams}{\boldsymbol{\Theta}}
\newcommand{\nparams}{\boldsymbol{\nu}}
\newcommand{\extparams}{\boldsymbol{\Theta}_{\rm ext}}
\newcommand{\atmparams}{\boldsymbol{\Theta}_{\rm atm}}

Traditional likelihood-based Bayesian inference techniques, like nested sampling, need to explore the joint space of all model parameters, $\hparams$, even if in many atmospheric retrieval studies, only the marginal posterior of a small subset, $\iparams$, is of interest. As the number of free parameters increases, this becomes a severe computational bottleneck.

Simulation-based inference allows the posterior of interest to be estimated directly using only prior samples from $p(\iparams)$ and corresponding synthetic spectra, $\mathbf{D}$, generated by a stochastic forward simulator, which represents the marginal likelihood:
\begin{equation}
p(\mathbf{D}|\iparams) = \int p(\mathbf{D}|\nparams,\iparams)p(\nparams|\iparams)\mathrm{d}\nparams,
\end{equation}
where $\boldsymbol{\nu}$ are the nuisance parameters ($\hparams=(\iparams,\nparams)$), which are randomly sampled in the simulator. This elegantly bypasses the explicit, resource-intensive exploration of the joint posterior and allows the forward process to model arbitrarily complex physical and observational setups.

The particular approach chosen for this work, called \textit{neural ratio estimation} (NRE) \citep{hermans_likelihood-free_2020}, trains a neural network to estimate the ratio:
\begin{equation}
\label{eq:ratio}
r({\iparams},\mathbf{D})
\equiv \frac{p(\iparams,\mathbf{D})}{p(\iparams) p(\mathbf{D})}
= \frac{p(\mathbf{D} | \iparams)}{p(\mathbf{D})}
= \frac{p(\iparams | \mathbf{D})}{p(\iparams)},
\end{equation}
by minimising the binary cross-entropy loss between joint and marginal parameter--data pairs, respectively from $p(\iparams,\mathbf{D})$ and $p(\iparams) p(\mathbf{D})$. The resulting estimator, $\hat{r}$, when multiplied by the prior, directly provides the desired marginal posterior distribution: $p(\iparams|\Data) \approx \hat{r}(\iparams,\Data) \times p(\iparams)$.

Because the neural network is trained only once and can then be evaluated in a fraction of a second for various (simulated or real) data sets, neural SBI is said to be \textit{amortised}: this means that it can be used for large-scale, population-level analyses that are computationally prohibitive with standard retrieval techniques.

\subsubsection{Parameter groups}\label{subsec:2d_joints_intro}
In principle, $\iparams$ can contain as many parameters as needed; in practice, however, the resulting high-dimensional posterior cannot be easily represented in plots or in the minds of scientists, so only certain 1- or 2-dimensional marginal projections are shown. This is equivalent to inferring, marginally of each other, many groups of parameters $\iparams_1$, $\iparams_2$, etc.\@: for example, all pairs of parameters of interest, to form a so-called corner/triangle plot that uncovers the (two-way) correlations that are present \emph{a posteriori}.

With NRE, a corner plot can easily be created by training multiple ratio estimators $\hat{r}_1$, $\hat{r}_2$, etc.\@ in parallel using the same simulations. Each $\hat{r}_i$ treats the parameters in all other groups $\iparams_{j\neq i}$ as part of the nuisances $\nparams$ and marginalises them out. Still, the estimators can be combined into a common network that uses a shared data pre-processor ("summariser") to efficiently extract information (a data representation) that is useful for inferring many parameters.

Finally, to derive the one-dimensional marginals on the diagonal, one can again train bespoke 1-dimensional ratio estimators or---the method we choose---average the corresponding projections of all two-dimensional posteriors that include a given parameter. Ideally, these should be identical, but training imperfections may lead to small differences (hence the need for averaging): an example is shown in Figure~\ref{fig:combined_marginals}.

\subsubsection{Autoregressive NRE}
Regardless of the benefits/sufficiency of marginal inference, as discussed above, during training, it is often beneficial to provide the true parameter values for (some of) the nuisance parameters as part of the data, which makes the inference task easier. Concretely, the ratio estimator
\begin{equation}
    r(\iparams, [\nparams, \Data]) \equiv \frac{p(\iparams,\nparams,\Data)}{p(\iparams)p(\nparams,\Data)} = \frac{p(\iparams|\nparams,\Data)}{p(\iparams)}
\end{equation}
can be marginalised over the posterior for the "conditioning" parameters, $p(\nparams|\Data)$, to evaluate the marginal posterior for $\iparams$:
\begin{equation}
    p(\iparams|\Data) = p(\iparams) \times \int r(\iparams, [\nparams, \Data]) p(\nparams|\Data) \mathrm{d}\nparams.
\end{equation}
In turn, $p(\nparams|\Data)$ can also be approximated with NRE; "chaining" estimators in an auto-regressive fashion \citep[see][]{anaumontel_scalable_2024} then allows the full high-dimensional posterior to be evaluated:
\begin{equation}\label{eq:arnre}
     p(\iparams,\nparams|\Data) = r(\iparams, [\nparams, \Data]) \times r(\nparams, \Data) \times p(\iparams) p(\nparams).
\end{equation}

\subsubsection{Imposing external constraints}
\label{subsec:conditioning}
Often, some nuisance parameters are much better constrained from "external" data $\Dext$: for example, the surface gravity $\log g$ can be inferred from radial velocity data much better than from the transmission spectrum. In traditional retrievals, such constraints are imposed by using the \emph{posterior} from analysing $\Dext$, i.e.\@ $p(\nparams|\Dext)$, as a bespoke \emph{prior} for each object.\footnote{This is justified---in fact, it is the essence of Bayesian updating---if $\Data$ and $\Dext$ are independent, conditional on $\nparams$, and $\Dext$ is uninformative of $\iparams$.}

To implement this in our inference framework, while preserving amortisation, we can use the ratio estimators from \eqref{eq:arnre}, trained over a wide prior as usual, and impose the external constraint---which in general differs from one object to another---only during evaluation:
\begin{equation}\label{eq:ext-as-prior}
    p(\iparams,\nparams|\Data,\Dext) = r(\iparams, [\nparams, \Data]) \times r(\nparams, \Data) \times p(\iparams) \times p(\nparams|\Dext).
\end{equation}
This is a unique advantage of NRE over posterior estimation (NPE), which bakes in the training prior into the estimator, limiting its reuse.

Note that \eqref{eq:ext-as-prior} combines information about $\nparams$ from both $\Data$ and $\Dext$, whose modelling may not be equally robust: e.g.\@ 3D atmospheric effects \citep{pluriel_strong_2020} or stellar activity \citep{rackham_transit_2019} often render the surface gravity inferred from a transmission spectrum ($\Data$) unreliable.

In the present application, we apply external constraints on three parameters: the stellar radius $R_\star$, the surface gravity $\log g$, and the noise scale $\Omega$. We use fixed values for these, which is equivalent to using a delta distribution as conditioning distribution: $p(\nparams|\Dext)\to\delta(\nparams-\nparams_0(\Dext))$. In theory, one can also enforce other distributions. Section~\ref{subsec:logg_cond} applies Gaussian distributions for the surface gravity to assess if this additional information matters for the retrieval results.

The physical model has one final nuisance parameter: the planetary radius, $R_{\rm P}$, for which we do not provide an external constraint; instead, it is implicitly marginalised over during training. If its value is of interest, it can be easily and precisely inferred using a dedicated ratio estimator. Note that in this case the external constraint on the stellar radius, $R_\star$, is crucial to break the degeneracy since the spectrum can only constrain $(R_{\rm P}/R_\star)^2$.

\subsection{Network architecture}

\subsubsection{Normalisation of Spectral Data}
\label{sec:normalisation}

\citet{lueber_near-instantaneous_2025} provided unnormalised transmission spectra directly to the neural network during training. The narrow range of transit depths in their target-specific training set allowed the network to contextualise these absolute values effectively. In contrast, our generalised training set produces spectra that span orders of magnitude in overall transit depth, with individual absorption features ranging from a few to thousands of parts per million.

To assist the neural network in isolating the subtle signatures of molecular absorbers across this vast scale, we normalise each spectrum before input. We apply a per-sample min-max transformation, scaling every spectrum individually to the interval $[0,1]$. Normalisation removes this absolute scaling, reducing spectra with identical atmospheric properties to a single universal shape. To preserve the absolute depth information, we extract the minimum and maximum values of the unnormalised spectrum and provide them to the network as additional conditioning variables. The network utilises these values, alongside the explicitly conditioned stellar radius $R_\star$ to contextualise the physical scale of the observation.

\subsubsection{Noise Masking}
\label{sec:noise_mask}
Combining the baseline noise model and the error inflation parameter $\varsigma$ as in Eq.~\eqref{eq:variance} complicates the loss landscape of this highly degenerate problem. Thus, training the neural network to accurately infer the error inflation parameter can require a significant amount of training examples. 

To maximise training efficiency, we include a preprocessing scheme that explicitly isolates the observational noise. We smooth each spectrum in the training set using an inverse-variance-weighted moving average. The variance used for this weighting is derived directly from the scaled baseline noise model, defined as $\sigma_i^2 = (\Omega\eta_i)^2$. For a given spectral data point $F_i$, the smoothed baseline $\bar{F}_i$ is computed over a local window of seven data points as:
\begin{equation}
    \bar{F}_i = \frac{\sum_{j} F_j / \sigma_j^2}{\sum_{j} 1 / \sigma_j^2} \;,
\end{equation}
where the sum is taken over the local window. Subtracting this smoothed baseline from the raw observation yields a residual spectrum. Because the physical transmission signatures at this resolving power consist of broad molecular bands rather than sharp spectral lines, these residuals serve as a direct, empirical proxy for the instrumental noise.

We append these residuals to the network as an auxiliary input. Testing revealed that retaining this explicit noise masking scheme provides a subtle but important benefit, by improving agreement with the
nested sampling posteriors from real observational data. 

\subsubsection{ Network Architecture and Training Cost}
\label{subsec:Final_NN}
\begin{figure*}
	\includegraphics[width=.75\linewidth]{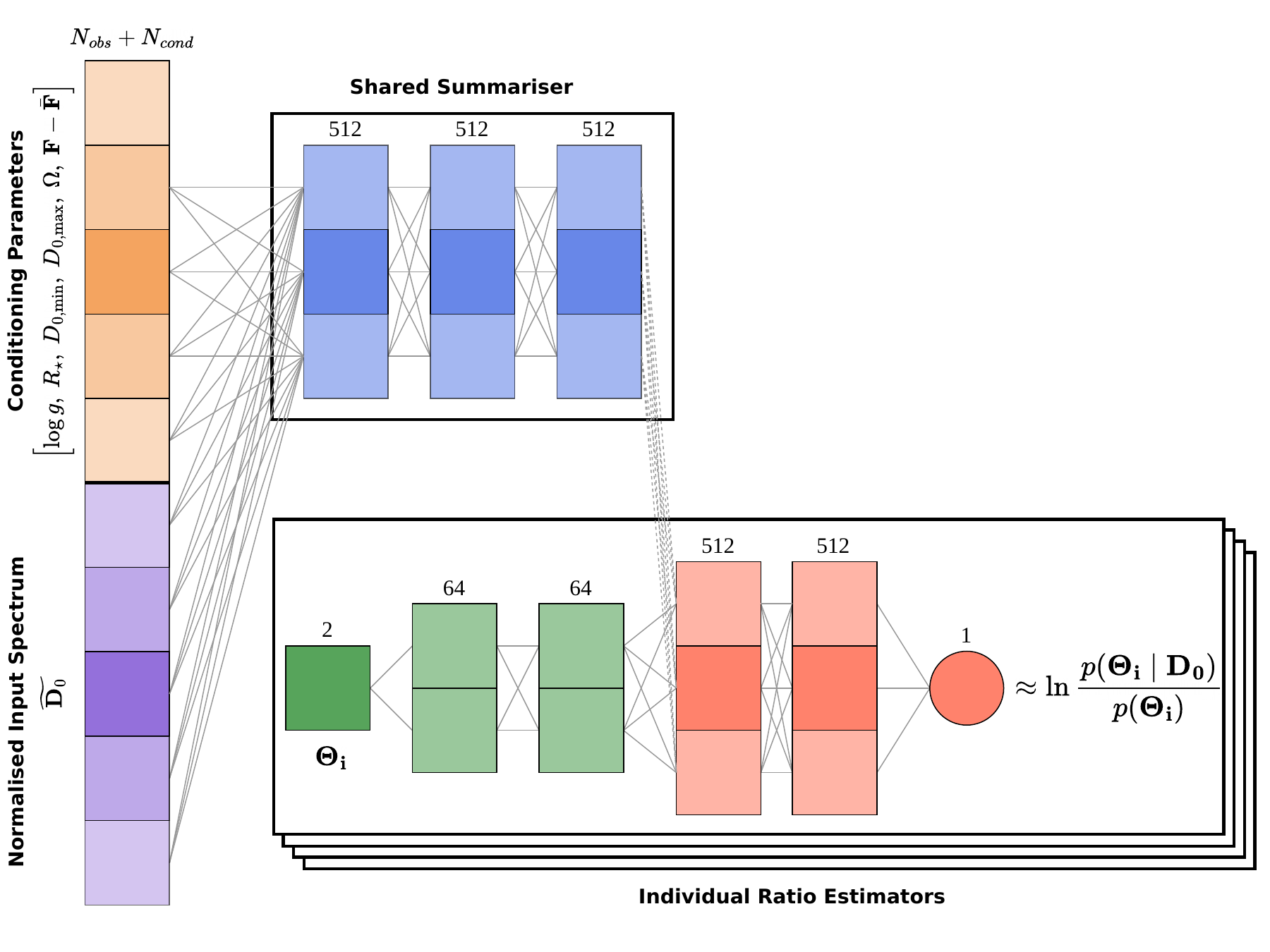}
    \caption{Neural network architecture \acronym. The
normalised transmission spectrum (violet) is supplied alongside
$\log g$, $R_\star$, the noise scale $\Omega$, the minimum and
maximum of the spectrum before normalisation
($D_{0,\min}$ and $D_{0,\max}$), and the noise residuals
$\mathbf{F}-\bar{\mathbf{F}}$ (orange). These inputs pass through
a shared summariser (blue). A separate ratio estimator (green
and red) then evaluates each selected two-parameter pair
$\boldsymbol{\Theta}_i$. Adapted from
\citet{lueber_near-instantaneous_2025}.}
    \label{fig:nn}
\end{figure*} 

Figure~\ref{fig:nn} illustrates the neural network architecture of \acronym. The network concatenates the normalised transmission spectrum with several conditioning parameters: values for $\log g$ and $R_\star$, the min-max scale, $\Omega_j$, and the residuals obtained after smoothing.
These combined inputs feed directly into a multilayer perceptron (MLP) consisting of three layers with 512 nodes each. We refer to this component as the \textit{shared summariser}. The shared summariser extracts features from the input
spectrum for use by all ratio estimators. Sharing these layers
reduces the amount of separate computation and training
required for each parameter pair. The subsequent estimators
use the shared features to evaluate their respective pairs.

Following the shared summariser, the architecture branches
into a separate ratio estimator for each selected two-parameter
pair $\boldsymbol{\Theta}_i$. Each estimator initially processes
its pair through a dedicated two-layer MLP with 64 nodes.
The network then concatenates this output with the global
features extracted by the shared summariser. Finally, a
secondary two-layer MLP, consisting of 512 nodes per layer,
outputs the estimated log-ratio $\ln\hat r_i$.

For training, we generate 100 000 synthetic spectra from the forward model, of which 90 000 are used for training and 10 000 for validation. The noise model is then applied to the spectra during each training epoch. The total upfront cost is approximately 45 minutes, where the generation of the spectra took about 15 minutes and the neural network training 30 minutes. Inference time is just 50 milliseconds once the network is trained. All runs were made on a single \texttt{NVIDIA V100} GPU. The comparative nested sampling runs with the same hardware took approximately 30 minutes each.
This makes the inference time including the generation of the training set and the training itself four times faster using SBI compared to nested sampling on the full set of six planets. Amortisation of upfront costs is reached after only two retrievals.

\section{Results}
\label{sec:results}
The results of this study are presented in two stages: first, the network's performance is validated on a set of synthetic spectra. Second, we apply the trained architecture to analyse a sample of six JWST transmission spectra.

\subsection{Performance on Synthetic Spectra}
Evaluating performance on synthetic spectra is a vital step in benchmarking any machine learning retrieval framework. Because the ground truths are known, modifications can be introduced to the data in a controlled environment to rigorously test the network's output.
To validate the performance of our network in a controlled environment, we generate a set of synthetic spectra to test the model's behaviour.
We select 1,000 spectra from the validation set and apply the
trained network to each one. We compare the resulting posterior
summaries with the known simulation parameters in
Section~\ref{sec:validation_eval}.
Performing such a validation analysis using traditional Bayesian methods, such as nested sampling, would be computationally prohibitive, as each individual evaluation would take half an hour rather than fractions of a second. Populating a single hexbin plot with 1000 spectral samples would require roughly 21 days of continuous compute time using our nested sampling setup. In contrast, it took minutes to generate the predictions for Figure~\ref{fig:hexbin} using our trained architecture. This over four orders of magnitude difference in
evaluation time illustrates the computational advantage
of amortisation for repeated retrievals.

\subsubsection{Validation Set Evaluation}
\label{sec:validation_eval}
\begin{figure*}\includegraphics[width=\linewidth]{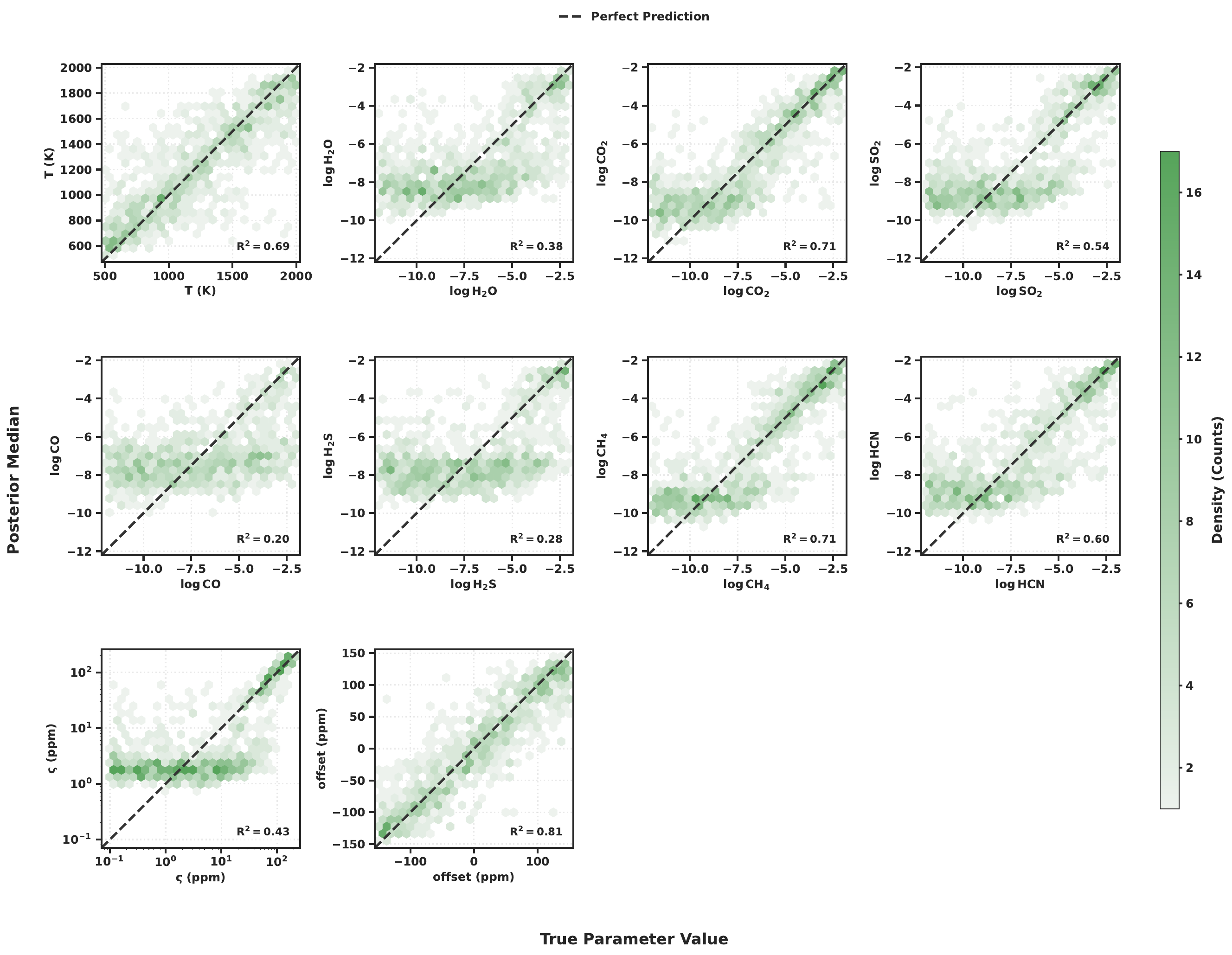}
    \caption{True-versus-inferred hexbin plots for the parameters of the cloud-free model evaluated on 1000 mock examples. The colour scale depicts density within each hexagonal bin. The coefficient of determination ($R^2$) quantifies the predictive accuracy for each parameter. A score of $R^2=1$ indicates perfect median predictions (aligning with the dashed line), whereas $R^2=0$ corresponds to a model that returns the mean of the prior distribution.}
    \label{fig:hexbin}
\end{figure*}

To validate our approach across a large dataset, we employ a true-versus-inferred evaluation scheme \citep[e.g.,][]{marquez-neila_supervised_2018}. Each spectrum from a set of 1000 independent validation spectra is passed through the trained network and the median of the 1D marginal posterior for each parameter is plotted against the known ground truth. This visualises the model's posterior reconstruction accuracy across the entire parameter space. Because scatter plots become severely crowded with 1000 evaluations, the parameter space is discretised into 25 hexagonal bins along the horizontal axis (hexbins) to illustrate more clearly the distribution of values.
Figure~\ref{fig:hexbin} presents the true-versus-inferred hexbin plots for our main cloud-free network. At sufficiently low abundances, a molecule's spectral
signature becomes too weak to constrain its abundance
precisely. The inferred posterior then becomes 
an upper bound, causing its median to plateau even as
the true abundance decreases further. Such a plateau (appearing as a horizontal deviation from the diagonal line of accurate prediction in Fig.~\ref{fig:hexbin}) therefore indicates the sensitivity limit of the data, rather than pointing at a failure of our method. 

In addition to visualising prediction density, we quantitatively evaluate the model's performance using the coefficient of determination ($R^2$). In this context, a model with perfectly accurate median predictions will score $R^2=1$ (indicated by the dashed line in Figure~\ref{fig:hexbin}), while a model that simply returns the mean of a uniform prior will score $R^2=0$. Models can yield a negative $R^2$ value if their predictions perform worse than simply returning the prior expectation. These scores assess the posterior medians as point
estimates, rather than the calibration of the full posteriors.
Among the inferred parameters, the NRS1/2 offset has
the highest $R^2$ score, at $0.81$. This is unsurprising since the offset leaves a clear, detectable jump (or lack thereof) across the spectra, making it the most straightforward parameter to predict. Similarly, the temperature is easily determined across its range, achieving a score of $R^2=0.69$. The network accurately predicts the temperature for the vast majority of cases in this validation set.
Conversely, the $R^2$ scores of the posterior medians for molecular
abundances vary strongly, ranging from $R^2=0.20$ for CO to $R^2=0.71$ for CH$_4$ and CO$_2$. This is expected, as the spectral contributions of CO within the NIRSpec G395H spectral range are secondary compared to the broad absorption features created by CO$_2$ or the distinct methane absorption near 3.4\,$\mu$m. Consequently, each molecule exhibits a specific range in parameter space where the network posteriors are highly accurate. Once the true abundance falls below the detection
threshold, the posterior medians plateau at values dictated
by that threshold and the lower prior bound.
For instance, CO$_2$ is accurately inferred down to an abundance of roughly $\log \mathrm{CO_2}=-7$. For abundances below this threshold, the median predictions plateau between this upper limit of $\log \mathrm{CO_2}=-7$ and the lower prior boundary of $\log \mathrm{CO_2}=-12$, settling near $\log \mathrm{CO_2}=-9.5$. The same behaviour is observed for the other molecular species and the error inflation parameter, $\varsigma$. For the latter, any added scatter below 40\,ppm becomes exceptionally challenging to detect, causing the model medians to naturally tend toward 1\,ppm.

\subsection{Application to the BOWIE-ALIGN Hot Jupiter Sample}
Having validated the model's performance on synthetic data, we now analyse the observational JWST dataset from the BOWIE-ALIGN survey.

\subsubsection{Overall Retrieval Results}
\begin{figure*}
    \centering

    \includegraphics[width=0.46\linewidth]{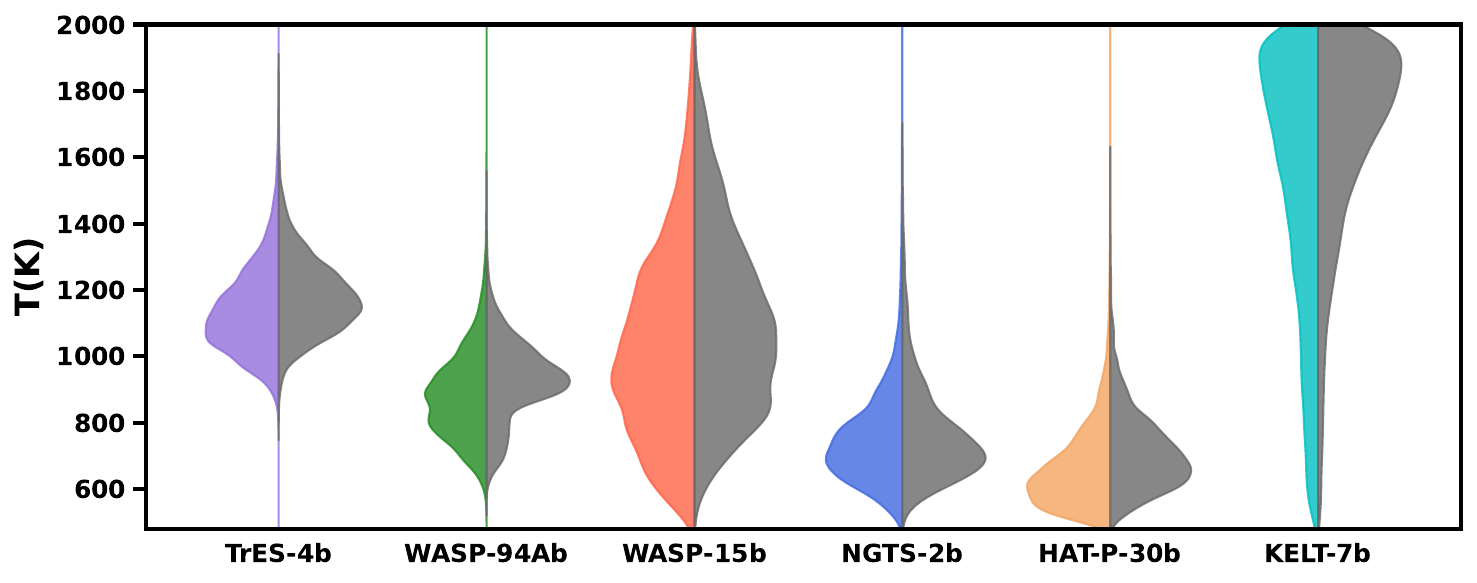}\hfill
    \includegraphics[width=0.46\linewidth]{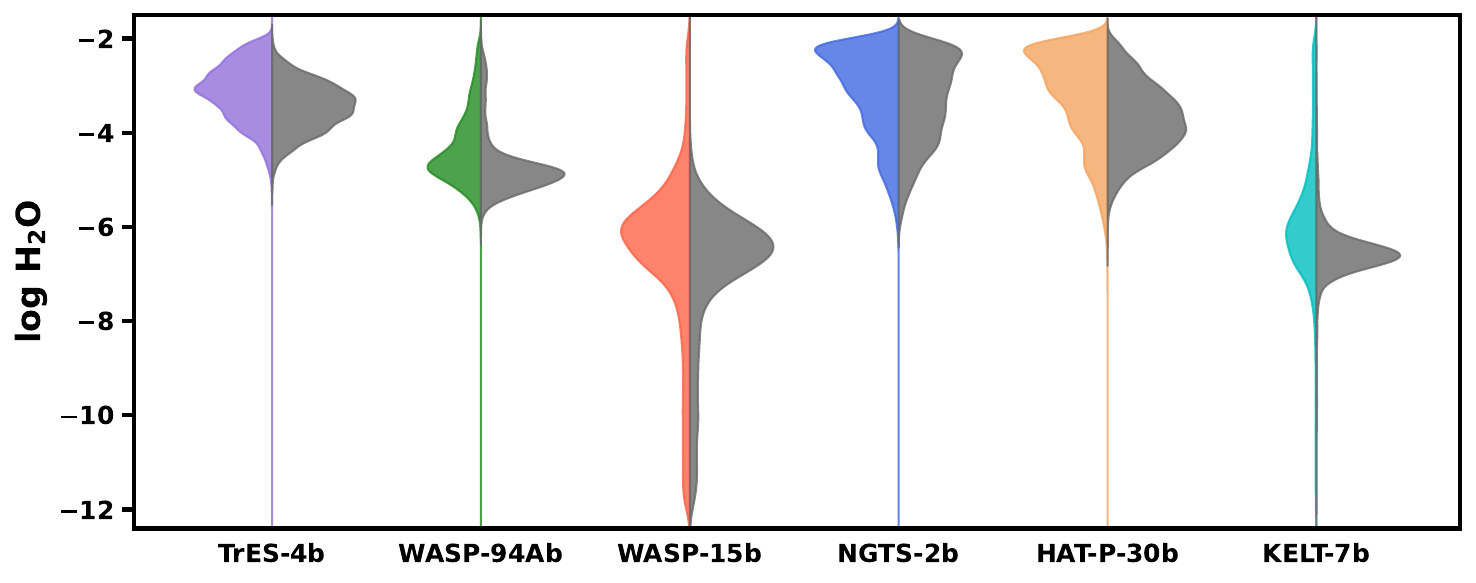}
    \\[1ex]

    \includegraphics[width=0.46\linewidth]{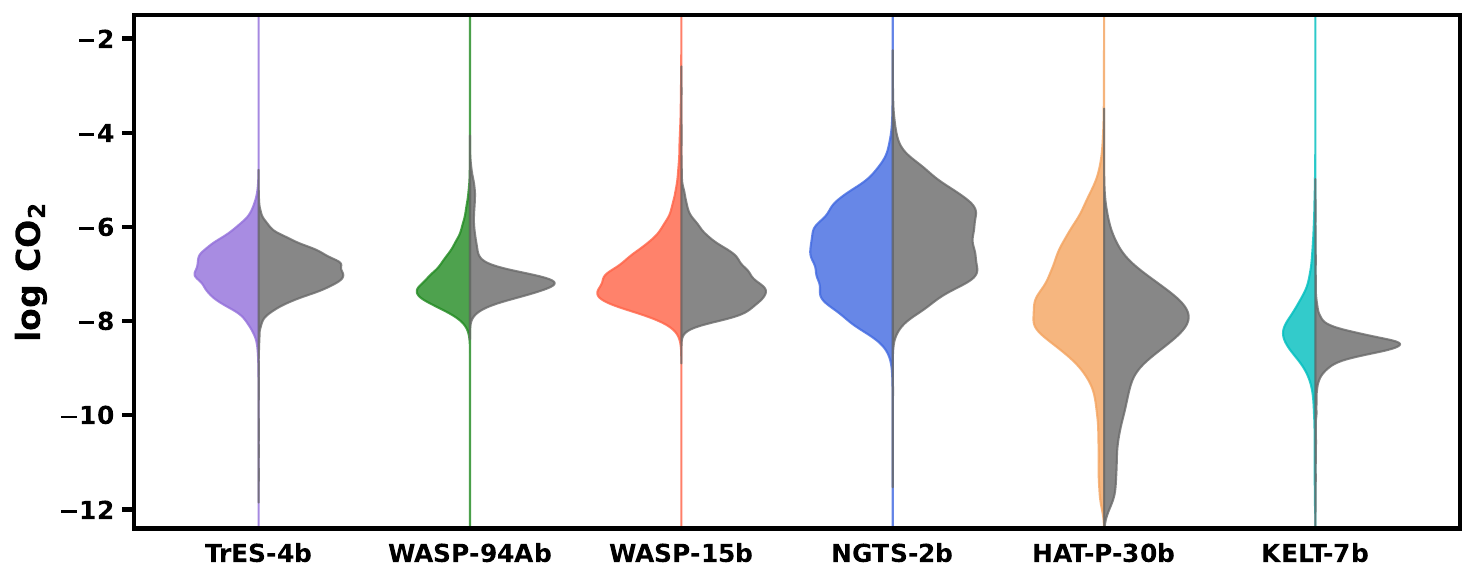}\hfill
    \includegraphics[width=0.46\linewidth]{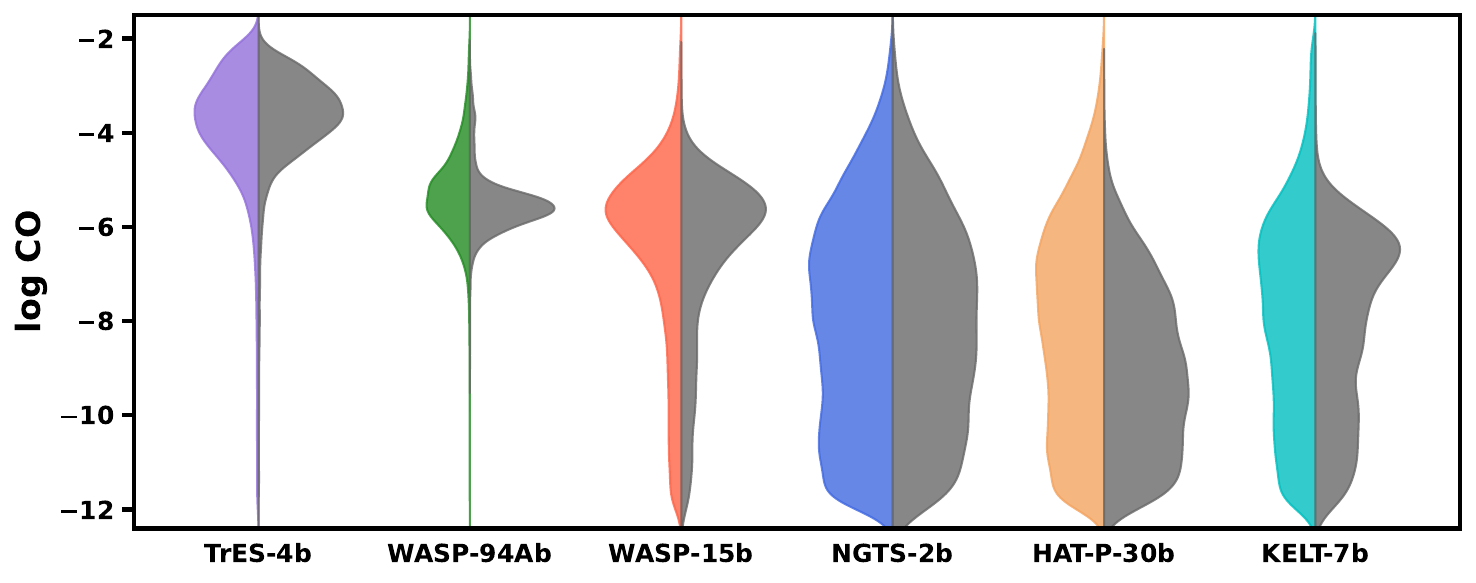}
    \\[1ex]

    \includegraphics[width=0.46\linewidth]{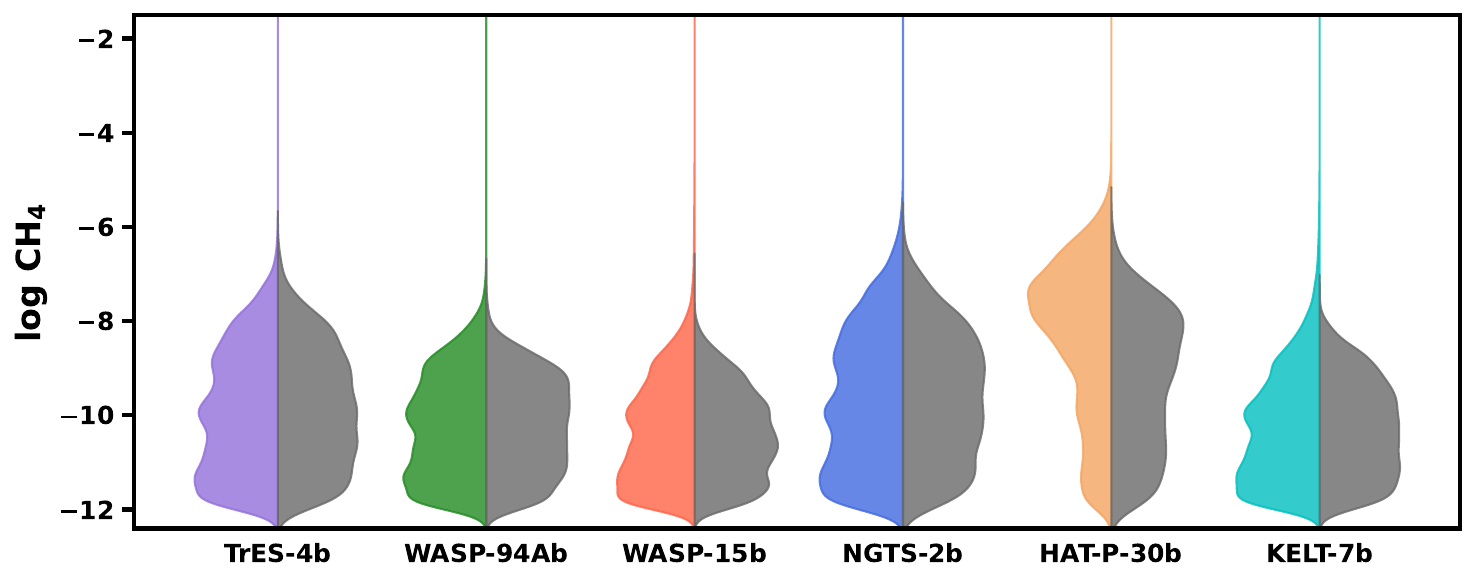}\hfill
    \includegraphics[width=0.46\linewidth]{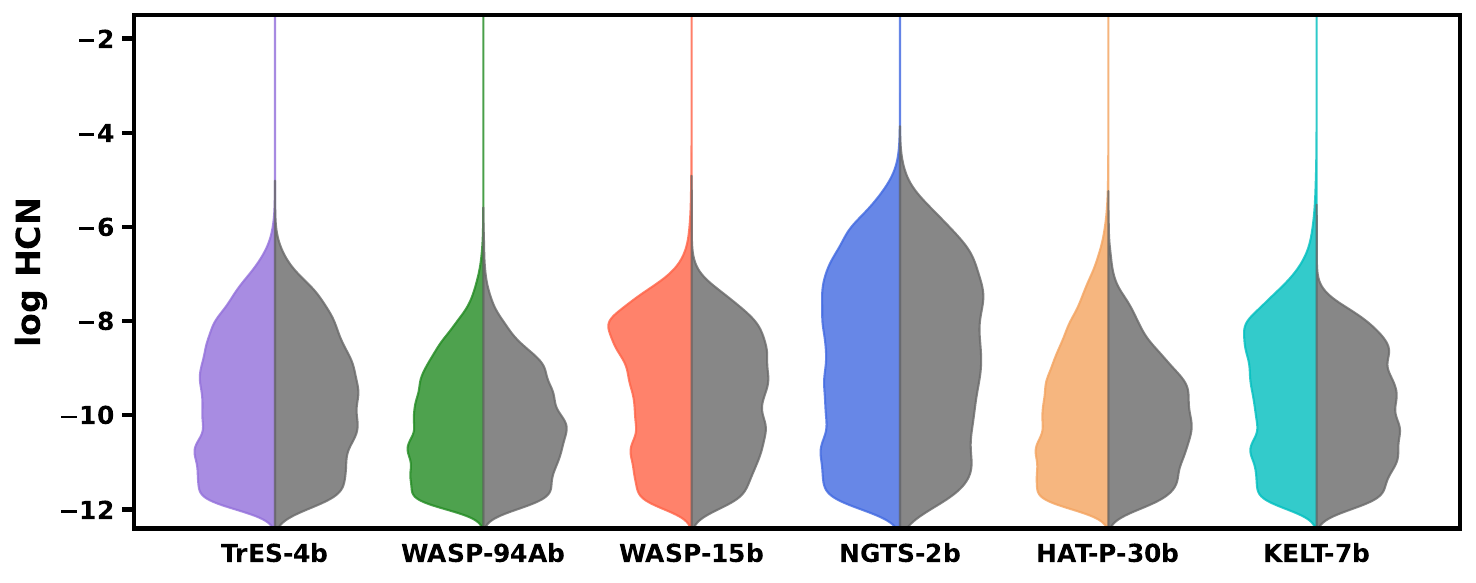}
    \\[1ex]

    \includegraphics[width=0.46\linewidth]{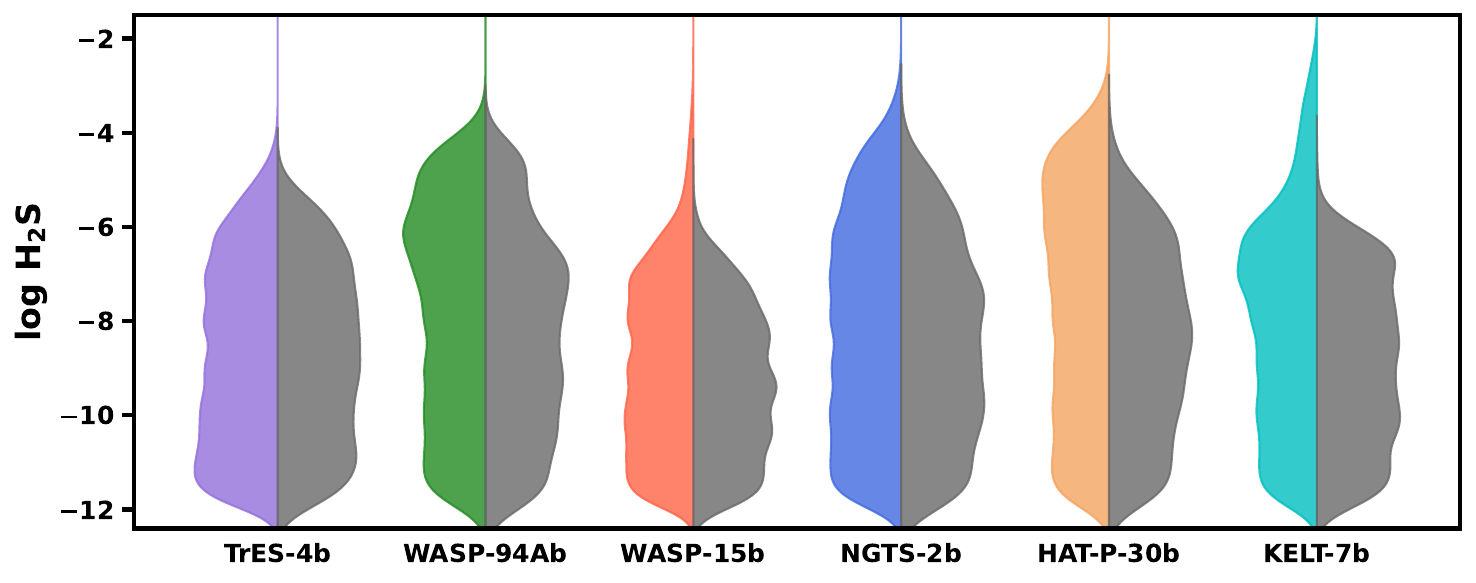}\hfill
    \includegraphics[width=0.46\linewidth]{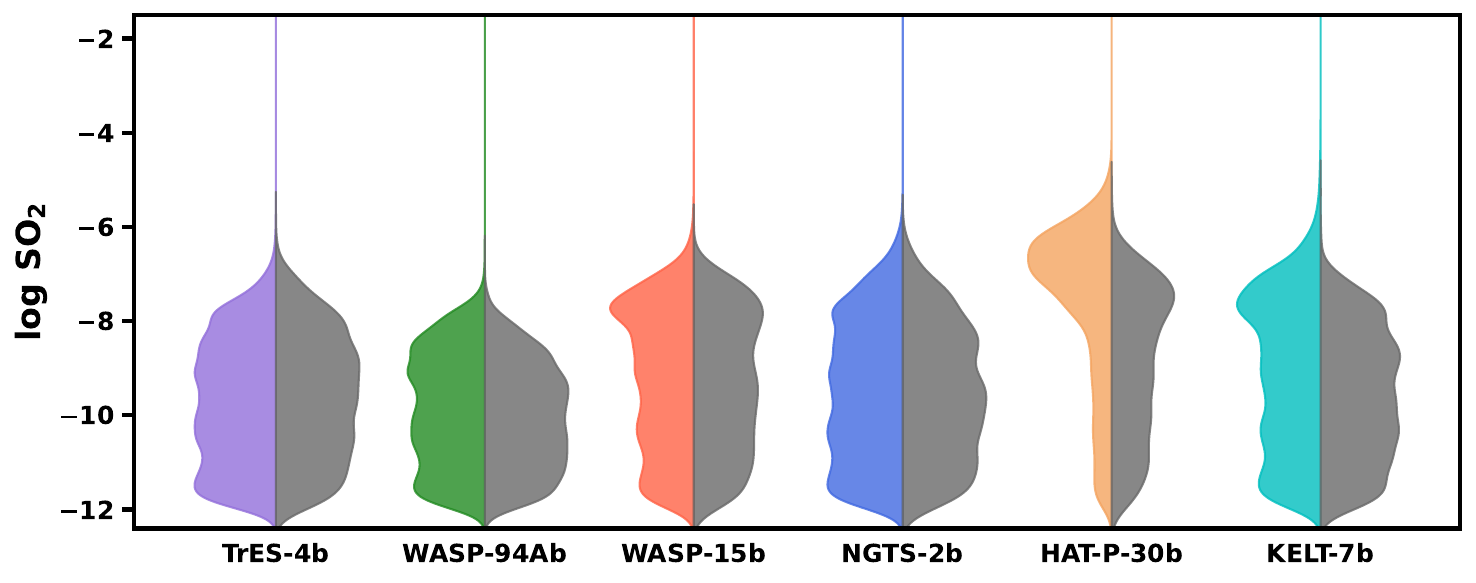}
    \\[1ex]

    \includegraphics[width=0.46\linewidth]{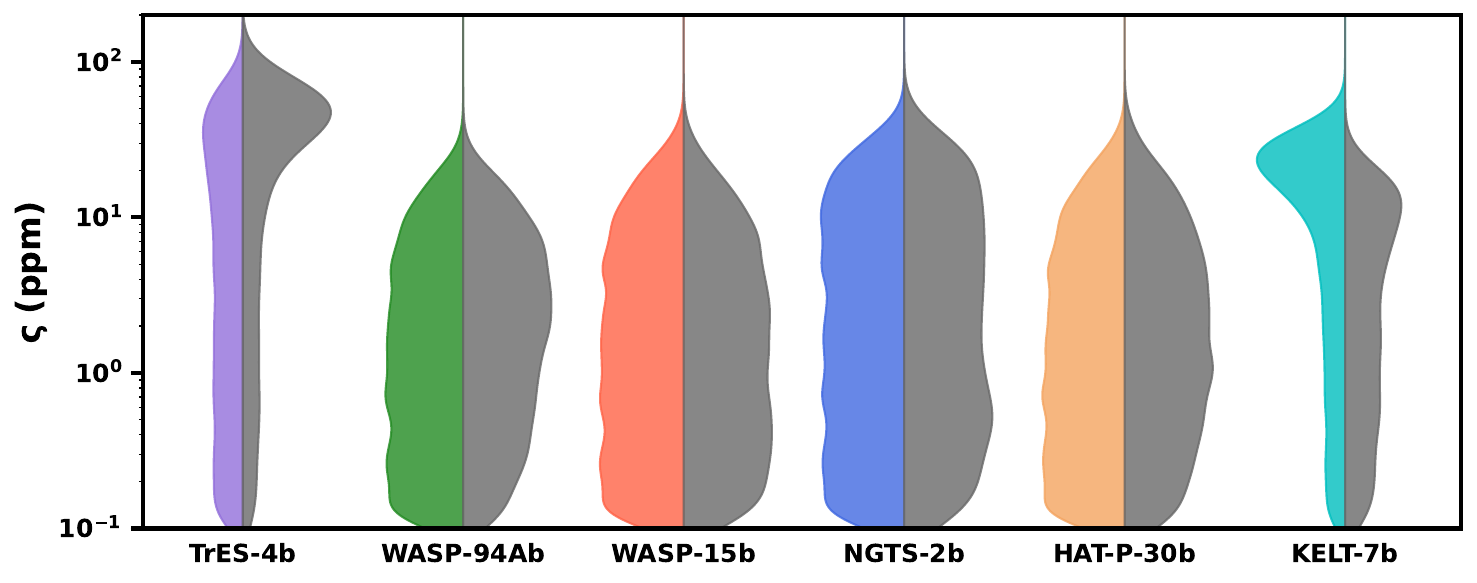}\hfill
    \includegraphics[width=0.46\linewidth]{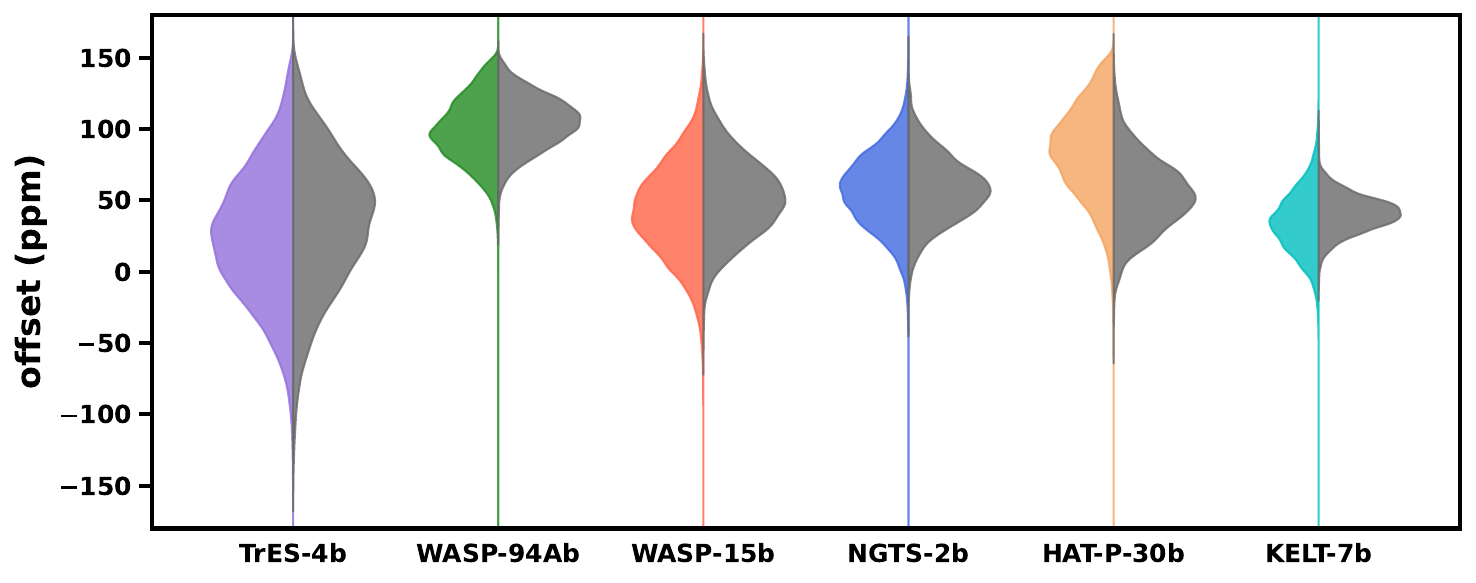}

    \caption{Violin plots comparing the 1D marginal parameter posteriors for all targets from \acronym\, (coloured) and the likelihood-based nested sampling retrieval (grey).}
    \label{fig:violin_summary}
\end{figure*}

We first compare the retrieval results from \acronym\, with the nested sampling benchmarks across all six targets.
Figure~\ref{fig:violin_summary} shows the one-dimensional marginal
posteriors.
The two inference methods exhibit excellent agreement across
the entire sample.
H$_2$O, CO$_2$, and CO are the only molecular species for which
we obtain both upper and lower abundance constraints in our sample. For CO,
these constraints are obtained for TrES-4b, WASP-94Ab, and WASP-15b while
the other targets yield only upper limits on CO. In contrast, the remaining species
(CH$_4$, HCN, H$_2$S, and SO$_2$) lack strong spectral features in
these observations and are constrained solely as upper limits.

\subsubsection{Example Posterior Result: WASP-94Ab}
\begin{figure*}
    \centering
    \includegraphics[width=\linewidth]{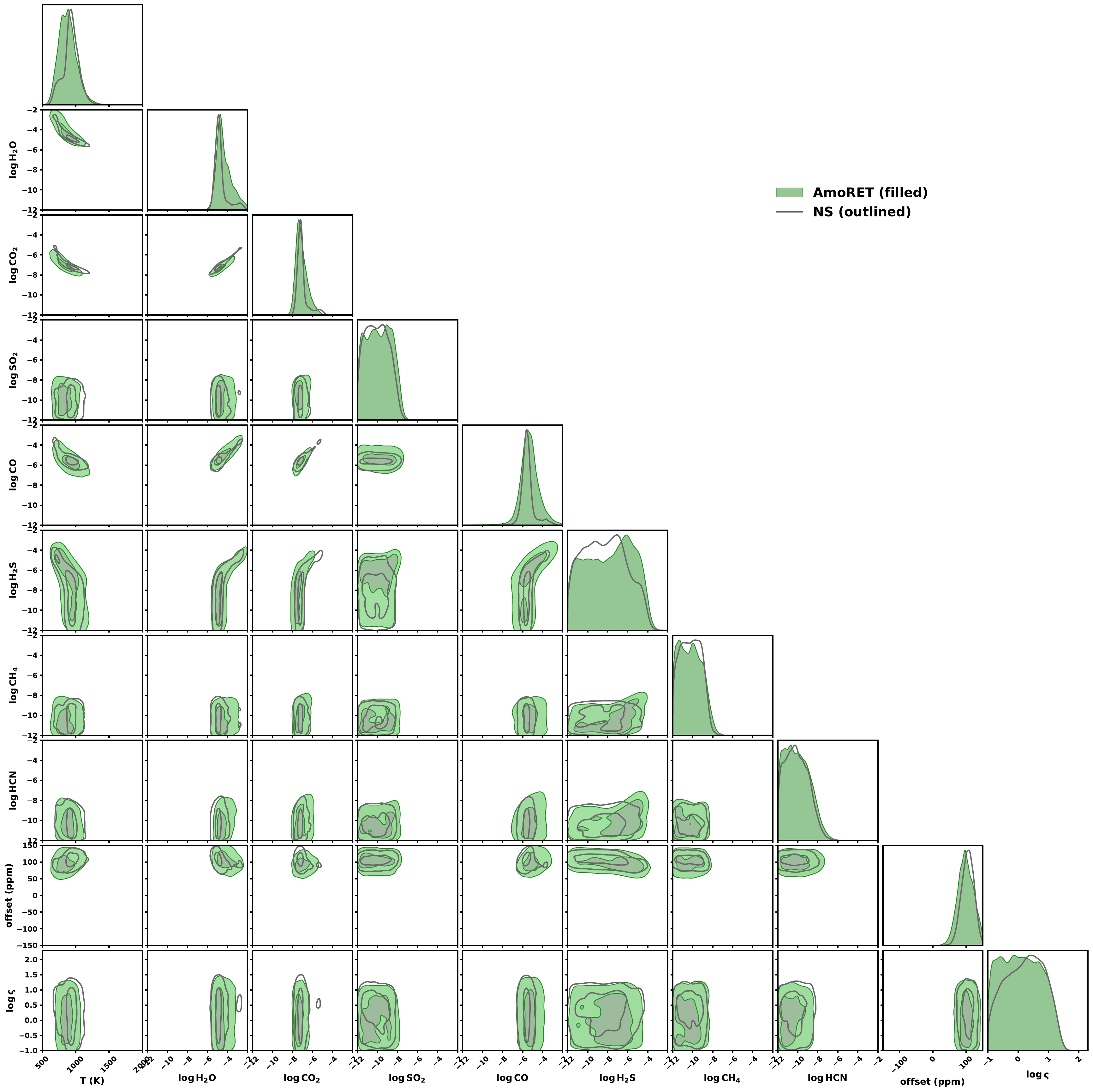}
    \caption{Comparison of two- and one-dimensional marginal posteriors for WASP-94Ab
    from nested sampling (grey, outlines) and \acronym\, (green, filled). The contours show the 1- and 2-$\sigma$ regions of the two-dimensional posteriors. The surface gravity is conditioned to a fixed value of $\log g=2.696$ (see Section~\ref{subsec:logg_cond}). While the nested sampling two-dimensional regions are obtained by marginalisation over the joint posterior, each \acronym\ 2D parameter posterior is estimated marginally by its own ratio estimator. The 1D \acronym\ marginals for each parameter are obtained by marginalisation over each 2D posterior that includes that target parameter and then averaging (see Section~\ref{subsec:2d_joints_intro}). 1D marginals are normalised to their peak for ease of comparison.}
    \label{fig:W94_Combined}
\end{figure*}

We next examine the two-dimensional marginal posteriors
for WASP-94Ab, shown in Figure~\ref{fig:W94_Combined}, to compare
the parameter correlations recovered by the two methods. The SBI posteriors exhibit excellent agreement with the benchmark nested sampling retrieval results and correlations between parameters are accurately captured.

The 2D posterior plots for the remaining planets are provided in Appendix Figures~\ref{fig:TrES_Combined}--\ref{fig:Kelt_Combined}.

\subsubsection{High Mean Molecular Mass Degeneracy}
\label{subsec:MMW_Deg}
Several BOWIE-ALIGN datasets exhibited retrieval solutions with mean molecular masses exceeding 3 amu \citep{kirk_bowie-align_2025,fairman_bowie-align_2026}. These solutions were ultimately rejected in those studies because hot Jupiters are believed to be overwhelmingly dominated by hydrogen and helium. Assuming a solar helium-to-hydrogen ratio of 0.17 \citep{kirk_bowie-align_2025}, the expected mean molecular mass is approximately 2.3 amu. In our benchmark nested sampling retrievals, this high-MMM degeneracy persisted only for NGTS-2b. Our initial SBI network, trained with an upper abundance bound of $\log X_i=-1$, gave substantially less precise MMM constraints than nested sampling for the other targets. With this bound, more than half of the training spectra had MMMs above 3 amu.
We therefore lowered the upper abundance bound to $\log X_i=-2$. This reduced the fraction of high-MMM spectra in the training set and improved agreement with the benchmark nested sampling posteriors. Future studies should investigate how MMM inference compares between NS and SBI for atmospheres with higher MMMs like sub-Neptunes \citep[e.g., TOI-270d with a MMM of 5.56 amu,][]{felix_evidence_2025}.

\subsection{Preference for Cloud-Free Models}
\label{sec:clouds_discussion}
To assess whether the cloud-free model is adequate for our
sample, we performed nested sampling retrievals with and without
a grey cloud deck. The Bayesian evidences modestly favour the
cloud-free model for all six targets
(Table~\ref{tab:bayes_evidences}), supporting its use for our
main comparison in the analysis above.

As detailed in Section~\ref{sec:phys_forward_model}, our cloud parametrisation is simplified to an opaque cloud deck with a single free parameter: the cloud-top pressure, $\log P_\mathrm{cloud}$. Across our sample, the inferred cloud-top pressures consistently converge around 1\,bar, placing the cloud deck deep within the atmosphere where its impact on the transmission spectrum is negligible. 

\begin{figure}
	\includegraphics[width=\linewidth]{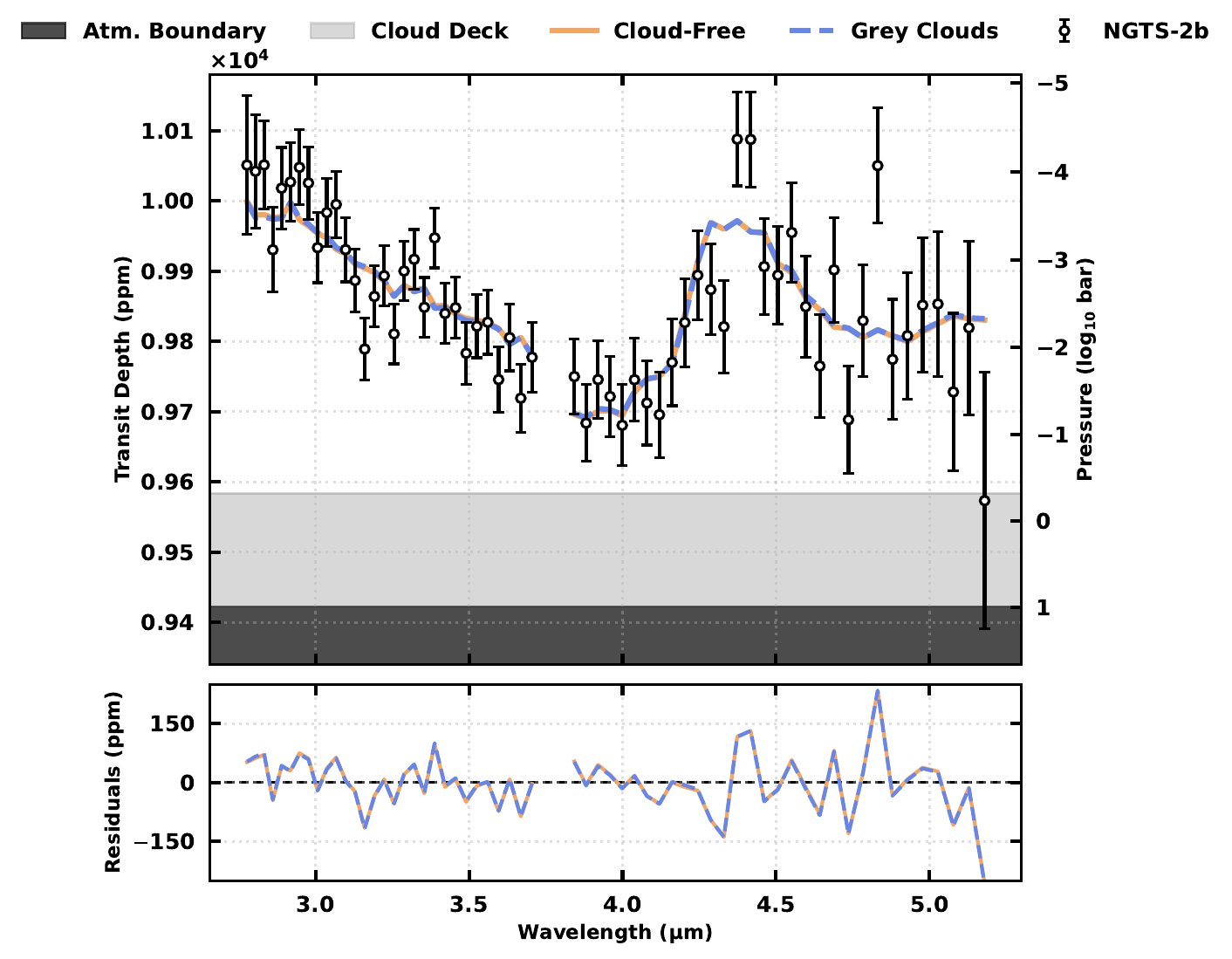}
    \caption{Comparison between cloud-free (CF) and grey cloud (GC) models for NGTS-2b. The inferred cloud-top pressure of the GC model sits well below the data points (excluding the last), having no impact on the spectrum and thus driving the model preference for the CF model.}
    \label{fig:NGTS_CLOUDS}
\end{figure}

Consequently, both the cloud-free and grey cloud models produce virtually identical spectra. This is clearly illustrated for NGTS-2b in Figure~\ref{fig:NGTS_CLOUDS}, which overlays the best-fit spectra from both models, given by the NS retrieval. Furthermore, Figure~\ref{fig:NGTS_CLOUDS} highlights the pressure level corresponding to the transit depth (derived from the planet's scale height), the lower numeric atmospheric boundary at 10\,bar, and the inferred cloud-top location. By placing the cloud deck well below the primary spectrum-forming region, the cloud parameter is rendered optically inactive.

Because the grey cloud model introduces an additional degree of freedom without improving the spectral fit, Occam's razor naturally penalises the added complexity~\citep{Trotta_2008}. This intrinsic penalty is quantitatively reflected in the resulting Bayes factors, which favour the simpler cloud-free model.

\citet{lueber_near-instantaneous_2025} demonstrated that the same SBI framework adopted here can be also exploited for Bayesian model selection. Future work could extend
this capability to our multi-target, amortised framework,
allowing rapid comparison of atmospheric models, such as
cloud-free and grey cloud models, without requiring separate
nested sampling runs for each target.
\begin{table}
	\centering
	\caption{Log-evidences ($\ln Z$) for models CF and GC, alongside the resulting log Bayes Factors ($\ln B_{\text{CF,GC}}$) across the analysed targets. For all observations, a cloud-free model is preferred over the grey cloud model. }
	\label{tab:bayes_evidences}
	\setlength{\tabcolsep}{6pt} %
	\small %
	\begin{tabular}{lcccc}
		\hline
		Target & CF ($\ln Z$) & GC ($\ln Z$) & $\ln B_{\text{CF,GC}}$ & $\log P_\mathrm{cloud}$ \\
		\hline
        \vspace{.2em}
		TrES-4b & $-389.27$ & $-390.51$ & $1.24$& $-0.09^{+0.67}_{-0.74}$ \\
        \vspace{.2em}
		WASP-94Ab & $-330.69$ & $-332.36$ & $1.66$& $-0.26^{+0.78}_{-1.08}$ \\
        \vspace{.2em}
		WASP-15b  & $-348.06$ & $-348.79$ & $0.73$& $-1.67^{+1.85}_{-0.83}$ \\
        \vspace{.2em}
		NGTS-2b & $-353.85$ & $-354.38$ & $0.53$& $-0.48^{+0.92}_{-0.83}$ \\
        \vspace{.2em}
		HAT-P-30b  & $-355.70$ & $-356.84$ & $1.15$& $0.06^{+0.58}_{-0.69}$ \\
		KELT-7b & $-313.30$ & $-315.48$ & $2.18$& $-0.33^{+0.84}_{-3.34}$ \\
		\hline
	\end{tabular}
\end{table}

\subsection{Conditioning on a surface gravity distribution}
\label{subsec:logg_cond}
The conditioning architecture of our network allows to construct a set of posterior distribution with respect to a given value of $\log g$ (Section~\ref{subsec:conditioning}). While the results shown thus far are conditioned on the reported literature value, one can also sweep through a distribution of values.
By assuming a Gaussian distribution with the given mean and standard deviation from external constraints (Table~\ref{tab:bowie_planets}), one can propagate their uncertainties to the posterior results.
Figures~\ref{fig:logg_conditioning_wasp94Ab} and \ref{fig:logg_conditioning_tres} show the resulting posterior, including the resulting $\log g$ posterior for WASP-15b and TrES-4b. The nested sampling posteriors plotted against the SBI results use the same mean and standard deviation for surface gravity but instead of conditioning the results over them, they use it as a prior. Constructing a conditioned result using nested sampling would take multiple runs and is therefore computationally infeasible for this study.
Because $\log g$ is used as a prior for NS, the posteriors can deviate from this prior if the data contains enough information to either further constrain the value or shift it away from its prior. Our SBI results on the other hand have their $\log g$ distribution fixed and surface gravity is not inferred.
The comparison shows that the NS retrieval for WASP-15b does not deviate from the given surface gravity value and correlations between surface gravity and other parameters are retrieved.
For TrES-4b however, the NS retrieval prefers surface gravity values close to $\log g = 2.5$ and below.
This shows that using proposed prior distributions as conditioning values might lead to differences between SBI and NS, if the latter pushes the surface gravity away from its prior. In our tests however, all other planets did not contain enough information to shift $\log g$ away from their prior distributions, justifying our SBI approach.
Moreover, for TrES-4b, SBI's posterior results are still in good agreement with NS for the other parameters despite the different surface gravity treatments.

\section{Discussion}
\subsection{Limitations}
\label{sec:limitations}
The current framework, while demonstrating the promise to accelerate inference very significantly with respect to current methods, has some limitations that
provide directions for further development:
\begin{enumerate}
    \item The inability to extract fully correlated joint posterior distributions across all parameters simultaneously.
    \item Obtaining best-fit spectra requires additional computational steps due to the lack of full parameter correlations.
    \item The need to assess inference accuracy on observations
that may suffer from model misspecification.
    \item Verifying inference accuracy
with more complex forward models and observations covering
a broader wavelength range.
    \item A network architecture requiring a fixed wavelength binning, which necessitates retraining for different data formats.
\end{enumerate}

Limitations (i) and (ii) could be addressed by training an
estimator of the full joint posterior, using neural posterior
estimation (NPE) \citep{vasist_neural_2023} or auto-regressive
NRE \citep{anaumontel_scalable_2024}. These approaches can
represent correlations between all inferred parameters,
although their accuracy would still require validation.
Auto-regressive NRE additionally requires a sampling step,
such as MCMC, to obtain joint posterior samples.

Alternatively, our marginal NRE estimates could provide a valuable prior (as the product of the 1D marginals) to guide a
subsequent retrieval using a traditional sampler and the original
likelihood. Restricting the parameter ranges
would reduce the computational cost while allowing the sampler
to recover the joint posterior and corresponding model spectra.
Any such restriction would need to retain all regions with
appreciable posterior probability to avoid excluding valid
solutions.

Regarding limitation (iii), extending the noise model to
include correlated noise could help represent observational
effects absent from the current training simulations. Such an
extension would require validation to assess whether it improves
inference accuracy. Comparisons with nested sampling can test
how closely the network approximates the posterior under the
same model assumptions, but agreement alone does not establish
that those assumptions adequately describe the observations. Generally, all likelihood-based methods suffer from this issue and it is not guaranteed that SBI behaves the same as nested sampling in such cases. Future work should focus on benchmarking different SBI techniques against nested sampling in various model misspecification cases to ensure unbiased results for real data.
Limitation (v) arises because data reduction pipelines do not automatically yield identical wavelength bins. Our architecture requires a fixed-size input vector, a constraint we currently bypass by utilising the standardised BOWIE-ALIGN survey. 
Even within this survey, the missing final data point in WASP-15b's spectrum required ad hoc imputation. 
As shown, the network's rapid evaluation allows to test a plausible range of values for this bin and examine how the inferred posteriors change. Future work could make use of similar approach, evaluating the network's response to disturbances to gain insights into how these would potentially bias retrievals \citep[e.g.,][]{welbanks_application_2023,clarke_perturb-c_2026}. 
The next iteration of architectures could integrate Transformer modules \citep{vaswani_attention_2017}, which can process variable-length inputs and map them into a fixed-size representation for the ratio estimators, eliminating the need for a fixed-sized input grid~\citep{zivanovic2026}.

\subsection{Outlook and Promise for JWST and Ariel}
This work demonstrated that machine learning techniques, specifically marginal NRE, have matured beyond proof-of-concept stage. By achieving excellent agreement with nested sampling across a diverse set of six challenging, real-world JWST observations from the BOWIE-ALIGN survey, we established \acronym\, as a fast, robust and highly scalable alternative to traditional atmospheric retrieval frameworks.

Because our network is fully amortised, the computational burden is shifted entirely to a (cheap) one-time training phase that can be completed prior to data acquisition. Once trained, the network yields near-instantaneous parameter estimations and 2D joint posteriors without any need for target-specific retraining. This enables rapid analysis of newly acquired JWST spectra
within the network's training domain. Networks trained with
different forward models could also support comparisons of
modelling assumptions and help identify cases that need
further investigation.
Applying the trained network to alternative reductions on the same wavelength grid would also test how sensitive the inferred posteriors are to data-reduction choices.
Furthermore, an ensemble of networks trained on a diverse library of forward models can be rapidly deployed to diagnose potential physical degeneracies and noise-induced biases before committing to resource-intensive traditional sampling.

Looking ahead, the ESA Ariel mission \citep{tinetti_chemical_2018,tinetti_ariel_2022} offers a promising
application for amortised SBI. If its spectra are provided on a
common wavelength grid, a single network could analyse multiple
targets, provided that its training simulations cover the relevant
planetary properties and observational noise levels. By reducing
the computational cost per target, amortised inference could
make atmospheric retrievals across large samples feasible with minimal computational cost
and thus enable large-scale population studies of exoplanetary atmospheres.
\section*{Acknowledgements}
MH and KH acknowledge partial financial support from the European Research Council (ERC) Geoastronomy Synergy Grant (grant number: 101166936). MH thanks Cyril Gapp, James Kirk, Annabella Meech and Anna Penzlin for helpful discussions about the BOWIE-ALIGN survey and its data products. MH thanks Bethany Burt and Hannah Dengler for their careful reading of the manuscript and their helpful suggestions.
MH acknowledges the IT Support Team of the Faculty of Physics at LMU for maintaining and supporting the HPC, storage, and computational infrastructure used in this work. RT acknowledges co-funding from Next Generation EU, in the context of the National Recovery and Resilience Plan, Investment PE1 Project FAIR ``Future Artificial Intelligence Research''. This resource was co-financed by the Next Generation EU [DM 1555 del 11.10.22]. RT is partially supported by the Fondazione ICSC, Spoke 3 ``Astrophysics and Cosmos Observations'', Piano Nazionale di Ripresa e Resilienza Project ID CN00000013 ``Italian Research Center on High-Performance Computing, Big Data and Quantum Computing'' funded by MUR Missione 4 Componente 2 Investimento 1.4: Potenziamento strutture di ricerca e creazione di ``campioni nazionali di R\&S (M4C2-19)'' - Next Generation EU (NGEU).

\section*{Data Availability}
The data is available upon reasonable request.

\bibliographystyle{mnras}
\bibliography{Amortised_SBI} %

\onecolumn
\appendix
\section{Additional Plots}

\begin{figure}
    \centering    
    \includegraphics[width=.5\linewidth]{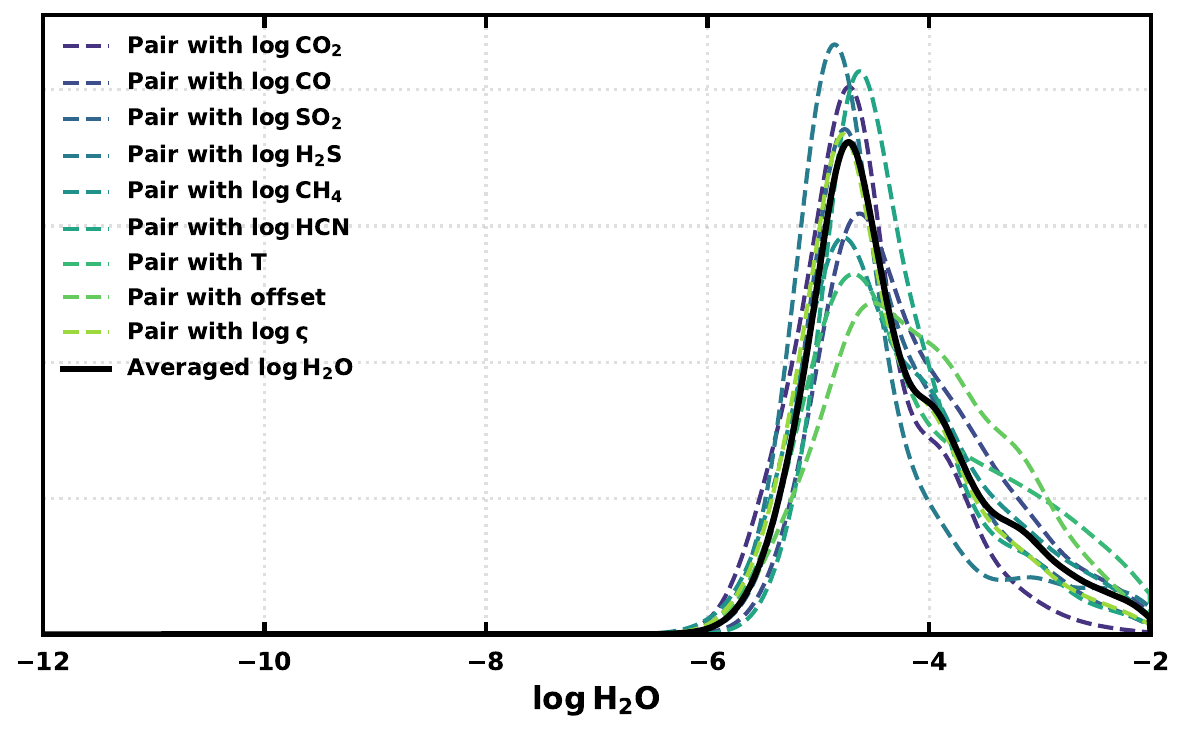}
    
    \caption{Individual marginals for the  water abundance from their respective 2D joint posterior and the averaged marginal posterior used for the final result. Taken from the analysis of the real dataset for WASP-94Ab.}
    \label{fig:combined_marginals}
\end{figure}

\subsection{Corner Plots for all Real Observations}

\begin{figure}
    \centering
	\includegraphics[width=\linewidth]{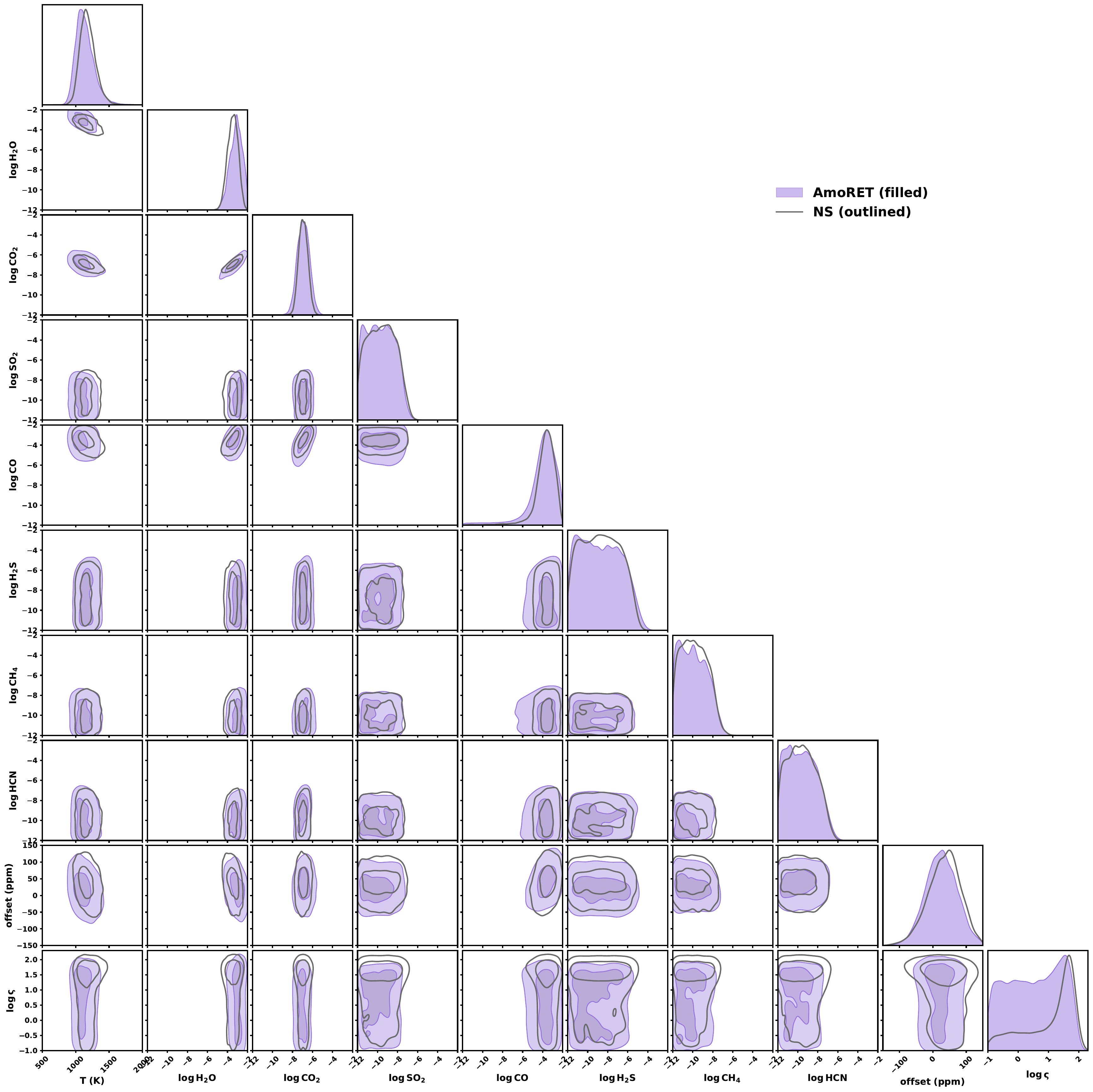}
    \caption{Same as Figure~\ref{fig:W94_Combined}: comparison of 2D and 1D marginal posteriors from nested sampling (grey) and \acronym\, (purple) for TrES-4b.}
    \label{fig:TrES_Combined}
\end{figure}

\begin{figure}
    \centering
	\includegraphics[width=\linewidth]{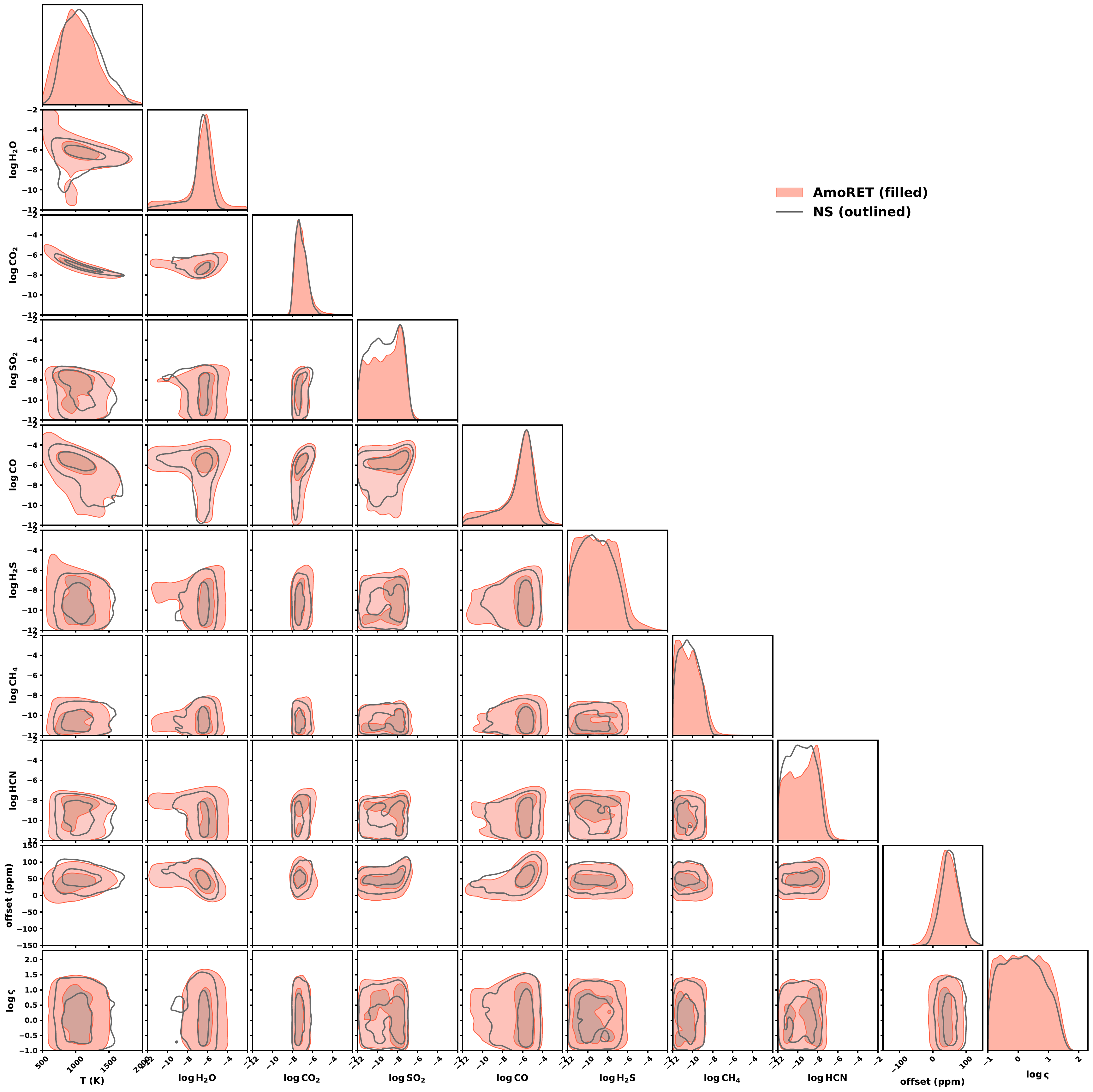}
    \caption{Same as Figure~\ref{fig:W94_Combined}: 2D joint posterior plots from nested sampling (grey) and \acronym\,(red) for WASP-15b.}
    \label{fig:W15_Combined}
\end{figure}

\begin{figure}
    \centering
	\includegraphics[width=\linewidth]{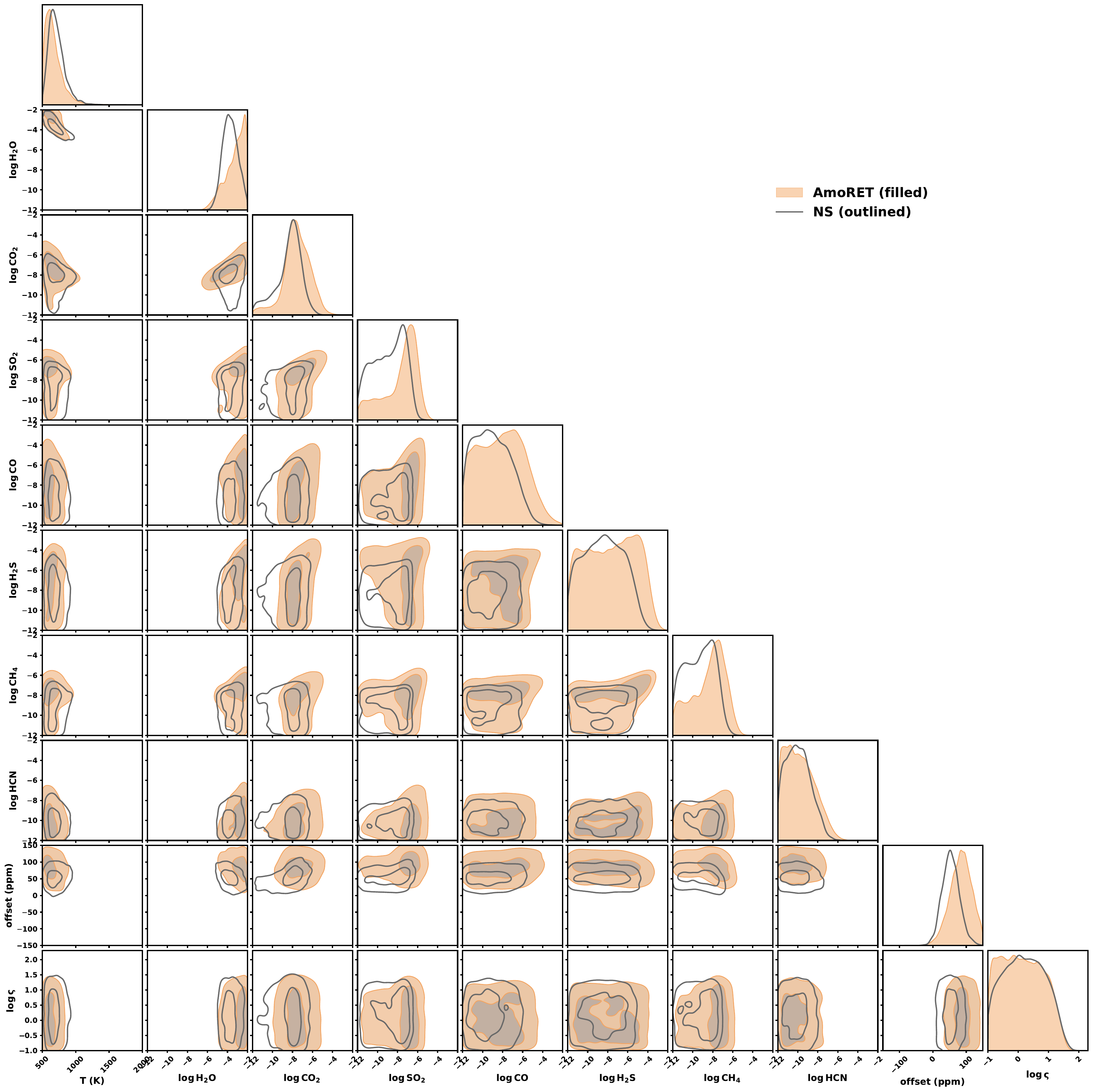}
    \caption{Same as Figure~\ref{fig:W94_Combined}: 2D joint posterior plots from nested sampling (grey) and \acronym\, (sable) for HAT-P-30b.}
    \label{fig:Hat_Combined}
\end{figure}

\begin{figure}
    \centering
	\includegraphics[width=\linewidth]{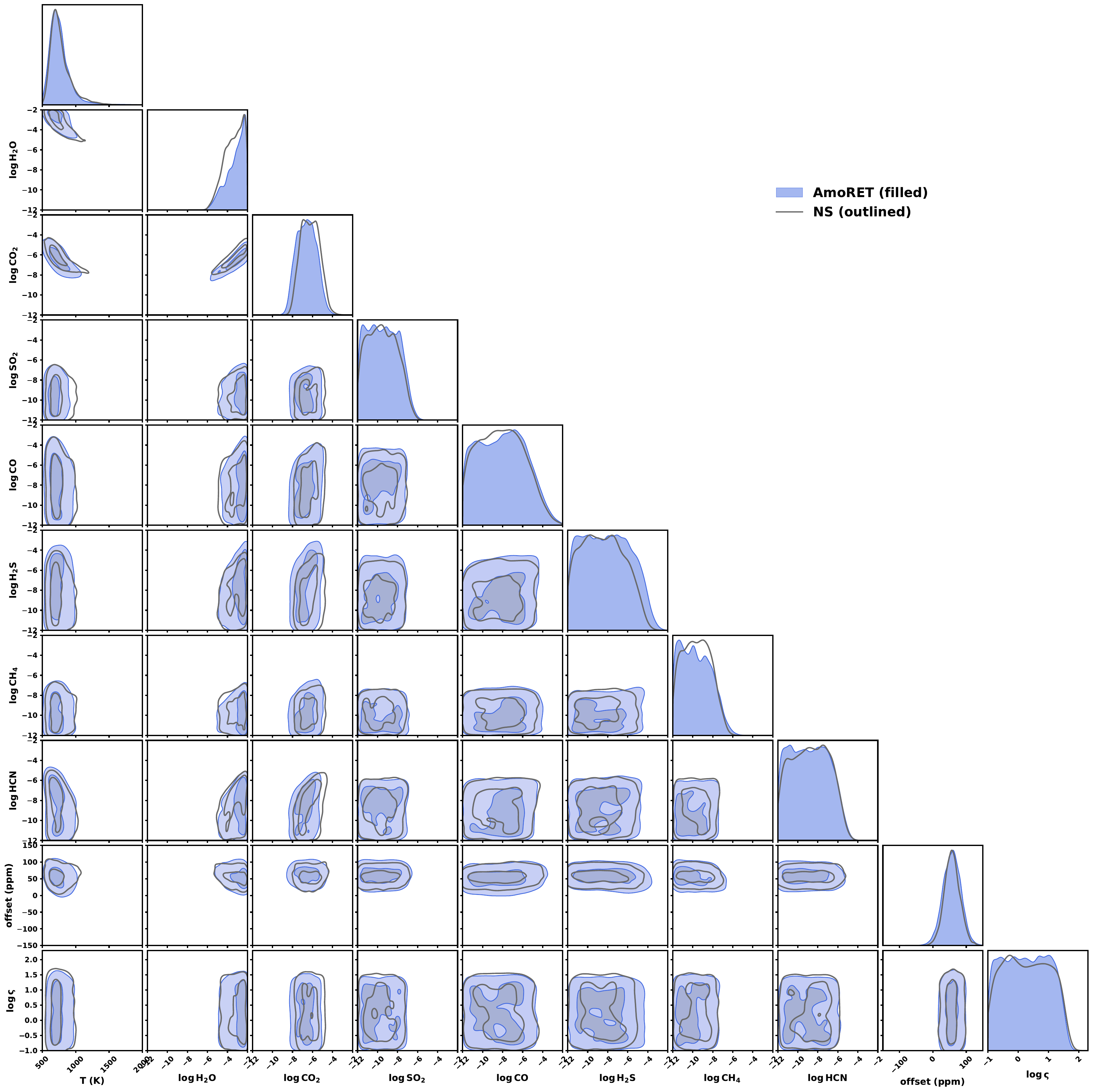}
    \caption{Same as Figure~\ref{fig:W94_Combined}: 2D joint posterior plots from nested sampling (grey) and \acronym\, (blue) for NGTS-2b.}
    \label{fig:NGTS_Combined}
\end{figure}

\begin{figure}
    \centering
	\includegraphics[width=\linewidth]{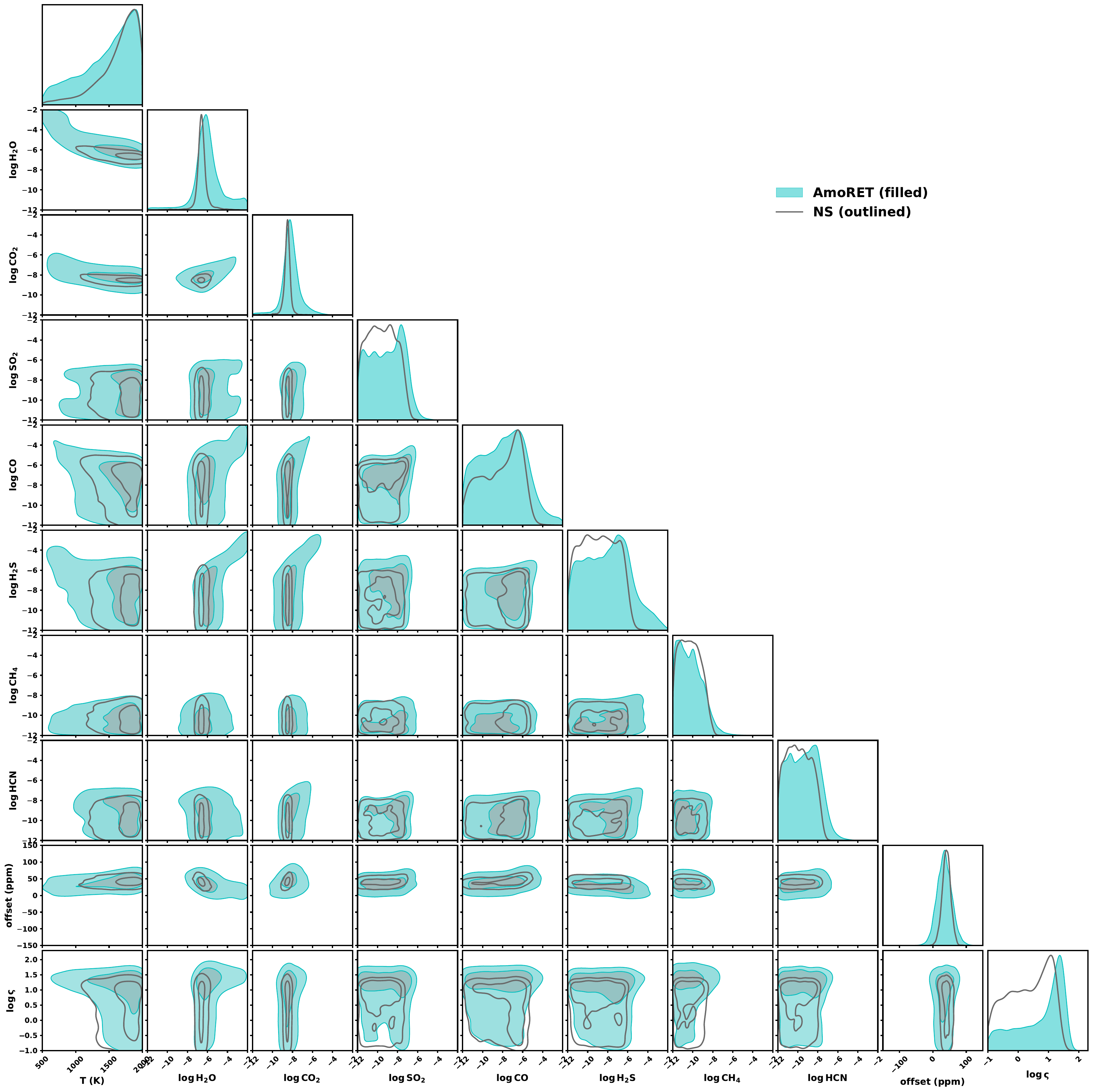}
    \caption{Same as Figure~\ref{fig:W94_Combined}: 2D joint posterior plots from nested sampling (grey) and \acronym\, (cyan) for KELT-7b.}
    \label{fig:Kelt_Combined}
\end{figure}

We show the corner plots comparing 1D and 2D marginal posteriors from \acronym\ with those obtained via nested sampling, in Figures~\ref{fig:TrES_Combined}--\ref{fig:Kelt_Combined}. This demonstrates excellent agreement between the two approaches. 
\clearpage
\subsection{2D Joint Plots for $\log g$ Conditioning}

\begin{figure}
    \centering
    \includegraphics[width=\linewidth]{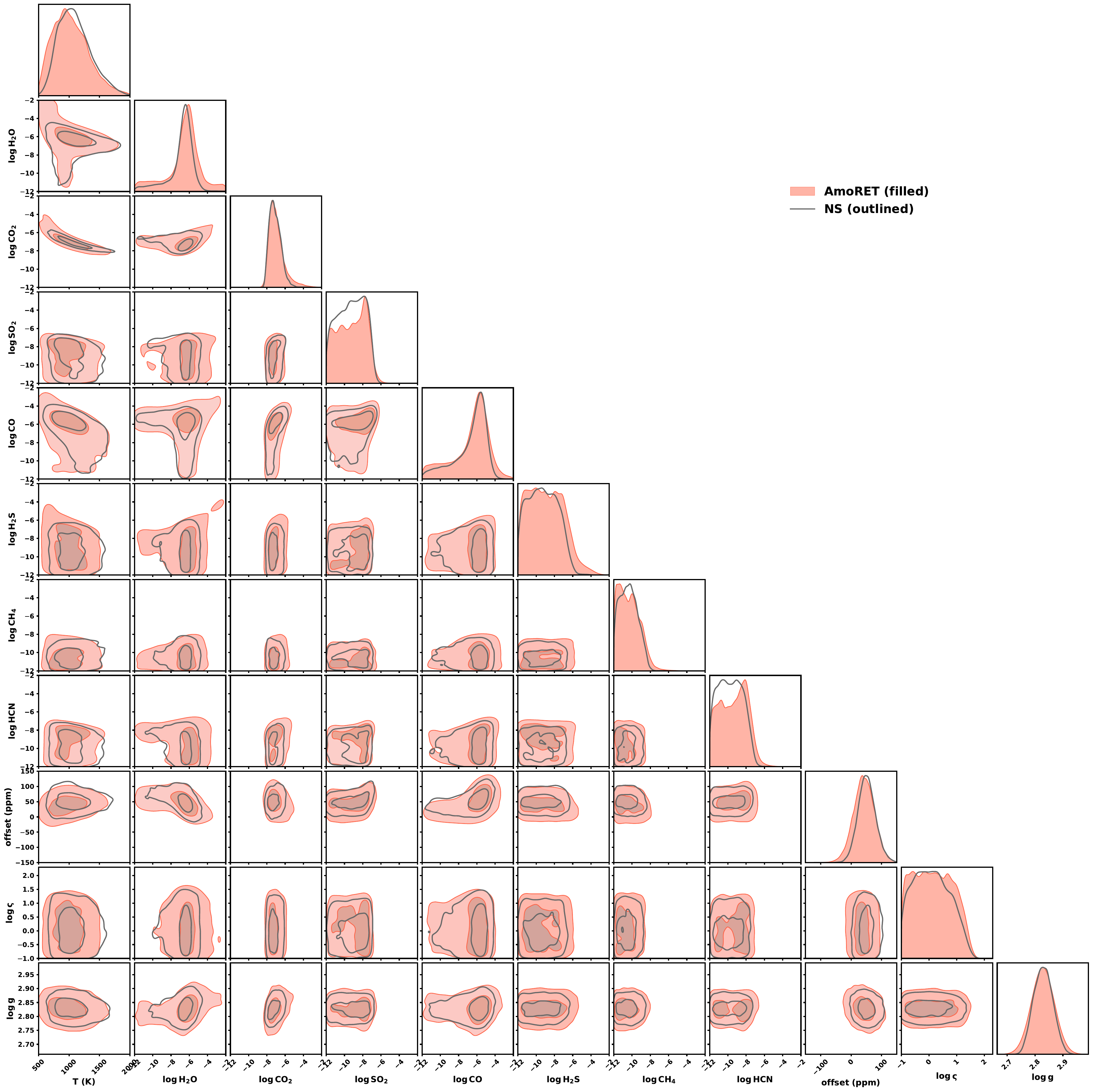}
    \caption{$\log g$-conditioned posterior distributions for WASP-15b.}
    \label{fig:logg_conditioning_wasp94Ab}
\end{figure}

\begin{figure}
    \centering
    \includegraphics[width=\linewidth]{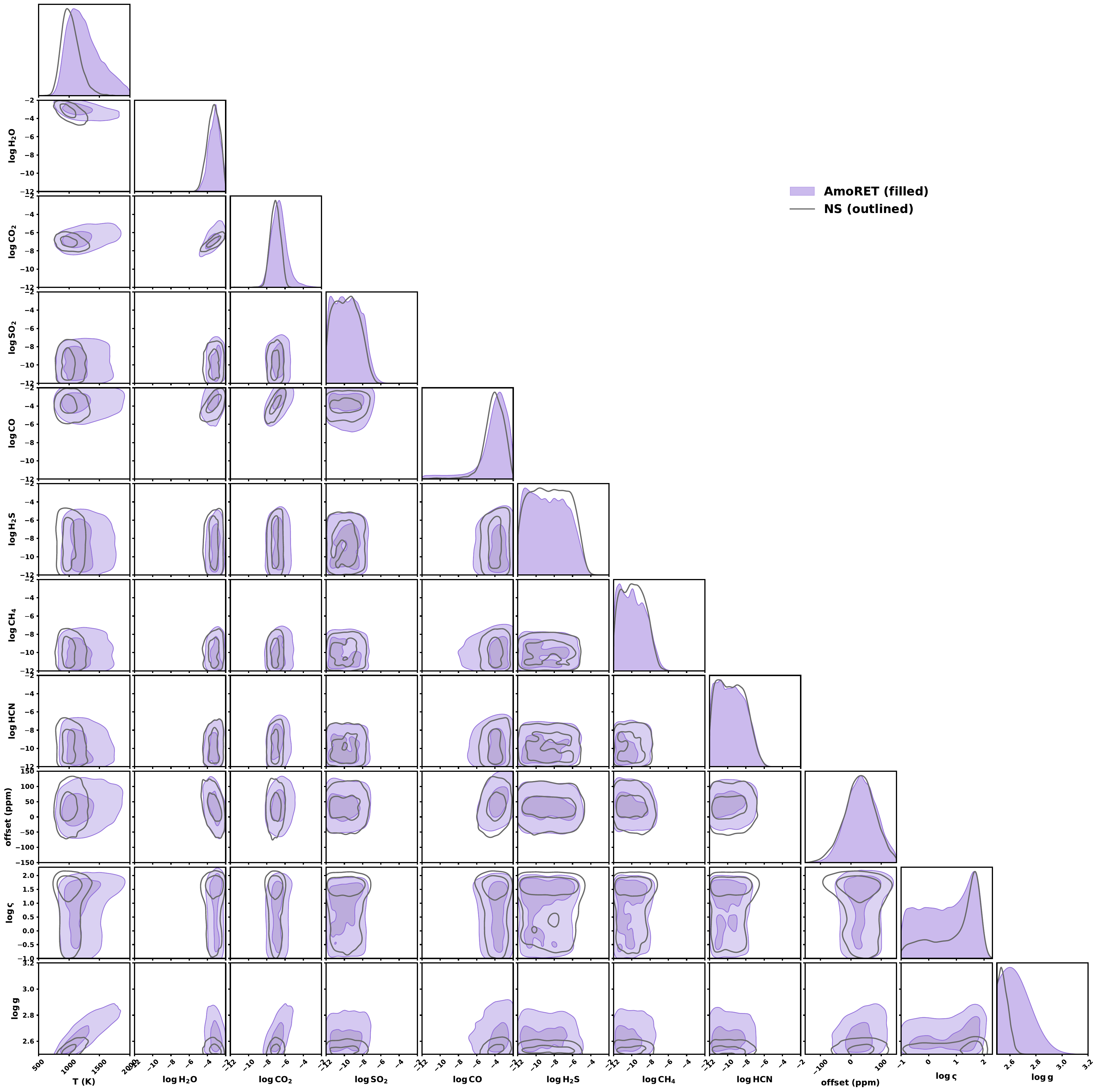}
    \caption{$\log g$-conditioned posteriors for TrES-4b.}
    \label{fig:logg_conditioning_tres}
\end{figure}

In Figures~\ref{fig:logg_conditioning_wasp94Ab} and \ref{fig:logg_conditioning_tres} we plot the $\log g$-conditioned posterior distributions for WASP-15b and TrES-4b, respectively. 

\clearpage
\subsection{Conditioning on WASP-15b's Missing Data Point}
\label{subsec:wasp15_cond}
\begin{figure}
    \centering
    \includegraphics[width=.99\linewidth]{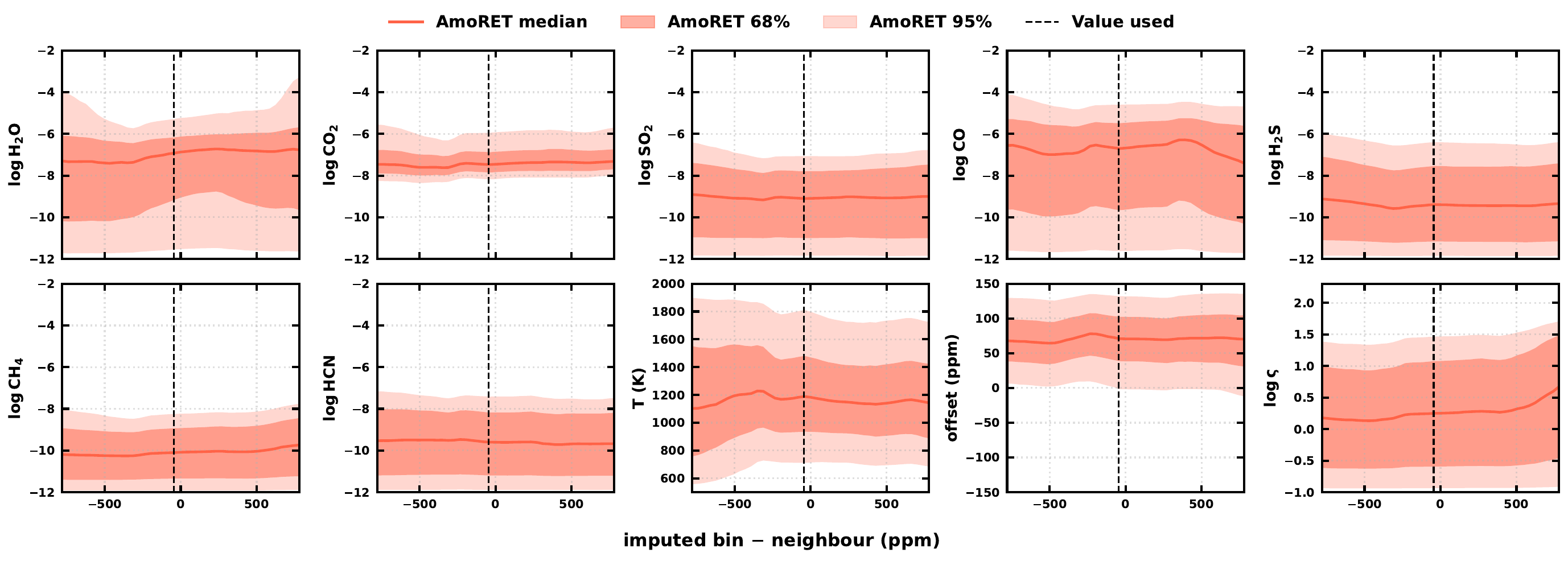}
    \caption{1D marginal posterior of each parameter on the y-axis with different values of the imputed data-point of WASP-15b on the x-axis (given in values of the distance to the data-point at $\sim5.13\mu$m). Most posteriors show little effect with a changing last data-point, while the error inflation parameter $\varsigma$ increases for larger values, which is expected as it resembles a scatter not captured by the forward model. The black dashed line shows the value used in the main analysis.}
    \label{fig:wasp15_missing_joint}
\end{figure}

As mentioned in Section~\ref{subsec:missing_data}, the WASP-15b data set has no value for
the reddest wavelength bin at $\sim5.18\,\mu$m. Our network needs the full set of
bins as input, so we fill this bin with a synthetic value placed 45\,ppm below the
neighbouring bin at $\sim5.13\,\mu$m. To check how this choice of imputation affects the
retrieval, we treat the missing bin as an unknown input and vary it. We evaluate
the network for 41 values evenly spaced within $\pm4\sigma$ of the neighbouring
bin, where $\sigma \approx 195$\,ppm is the uncertainty assigned to the missing
bin (Figure~\ref{fig:wasp15_missing_joint}). All other bins stay fixed. The network is amortised, so this sweep needs no
retraining and costs only a forward pass per value.
The posterior medians are not affected by the imputed data-point and stay the same for most parameters. Only for CO and $\varsigma$, the medians change for higher transit depths of the missing data-point. This is expected as the strongest CO contribution lies around the imputed bin and the error inflation parameter $\varsigma$ responds to the increasing scatter by expecting higher uncertainties. This analysis shows that our retrieval results for WASP-15b are robust against various scales of the imputed data-point.

\bsp	%
\label{lastpage}
\end{document}